\documentclass[twocolumn,twocolappendix,resetfootnote]{aastex702}
\usepackage{amsmath}
\usepackage{multirow}
\usepackage{mathrsfs}
\usepackage{amssymb}
\usepackage{CJKutf8}
\allowdisplaybreaks 
\usepackage{bm}
\defcitealias{Sakurai1960}{S60}

\begin{document}

\title{Shock Breakout from Compact Circumstellar Material in EP260321a/SN 2026gzf: A Unified Modeling of the X-ray and Early Optical Emission}

\author[0000-0001-8744-3813]{Guang-Lei Wu ({\upshape\begin{CJK*}{UTF8}{gbsn}吴光磊\end{CJK*}})}
\email{wuguanglei@mails.ccnu.edu.cn}
\affiliation{Department of Astronomy, University of Science and Technology of China, Hefei 230026, China; \href{mailto:jian.jiang@ustc.edu.cn}{jian.jiang@ustc.edu.cn}}
\affiliation{School of Astronomy and Space Sciences, University of Science and Technology of China, Hefei 230026, China}
\affiliation{Institute of Astrophysics, Central China Normal University, Wuhan 430079, China; \href{mailto:yuyw@ccnu.edu.cn}{yuyw@ccnu.edu.cn}}

\author[0000-0002-9092-0593]{Ji-an Jiang ({\upshape\begin{CJK*}{UTF8}{gbsn}姜继安\end{CJK*}})}
\email{jian.jiang@ustc.edu.cn}
\affiliation{Department of Astronomy, University of Science and Technology of China, Hefei 230026, China; \href{mailto:jian.jiang@ustc.edu.cn}{jian.jiang@ustc.edu.cn}}
\affiliation{School of Astronomy and Space Sciences, University of Science and Technology of China, Hefei 230026, China}
\affiliation{National Astronomical Observatory of Japan, 2-21-1 Osawa, Mitaka, Tokyo 181-8588, Japan}

\author[0000-0002-1067-1911]{Yun-Wei Yu ({\upshape\begin{CJK*}{UTF8}{gbsn}俞云伟\end{CJK*}})}
\email{yuyw@ccnu.edu.cn}
\affiliation{Institute of Astrophysics, Central China Normal University, Wuhan 430079, China; \href{mailto:yuyw@ccnu.edu.cn}{yuyw@ccnu.edu.cn}}

\begin{abstract}
The extragalactic fast X-ray transient EP260321a displays prompt thermal X-ray
emission lasting $\sim 10^3$~s and is followed by the supernova SN~2026gzf,
suggesting a supernova shock breakout (SBO) origin. However, it should be noted that a prominent blue optical excess appears during the
first day, between the X-ray emission and the rise of the supernova, which
has not yet been explained satisfactorily. 
In this work, we construct an elaborate
semi-analytical model that follows the dynamical evolution of the forward
shock breaking out from a compact circumstellar material (CSM) shell and the
reverse shock propagating inside the ejecta, together with the subsequent
cooling of the shocked material and the thermalization of photons. We then
show that, close to breakout, a moderate photon deficit allows the shock
to produce soft X-rays, while deeper shells reach thermal equilibrium. As the color temperature falls, the X-rays fade rapidly on the Wien
tail, while the internal energy stored in the shocked CSM and ejecta drives the early optical rise after a few hours. We fit the X-ray light curve, color temperature, and early optical data together and reproduce both emission phases for a CSM mass of $\sim 4\times10^{-5}\,M_\odot$ and a breakout radius of $\sim 100\,R_\odot$.
These unified fitting results establish EP260321a as a genuine SBO event and
indicate enhanced mass loss in the days before core collapse, as expected from
wave-driven envelope heating or binary interaction.
\end{abstract}


\section{Introduction}
Shock breakout (SBO) is the earliest electromagnetic signal from a core-collapse supernova (SN). As a radiation-mediated shock propagates outward toward the progenitor surface, radiation begins to escape when the optical depth ahead of the shock falls to $\tau\sim c/v$ \citep{Weaver1976}, where $v$ is the shock velocity. 
In compact stripped-envelope progenitors of SNe~Ib/Ic, breakout from the stellar surface produces X-ray flashes \citep{Matzner1999,
Calzavara2004,Nakar2010,Waxman2017}, in contrast to the longer UV breakouts and optical shock cooling emission observed from extended envelopes in Type~II and Type~IIb SNe \citep{Ensman1992,Woosley1994,Blinnikov1998,
Gezari2008,Schawinski2008,Rabinak2011,NakarPiro2014,Piro2015,Bersten2018,Piro2021,Zhao2026}. However, early spectroscopy shows that massive progenitors can be surrounded by dense circumstellar material (CSM) shortly before core collapse \citep{GalYam2014,Yaron2017,GalYam2022,JacobsonGalan2023}. When such CSM is optically thick, the shock remains radiation-mediated beyond the stellar surface and breaks out at a larger radius \citep{Li2007,Ofek2010,Balberg2011,Chevalier2011,Svirski2012,Suzuki2017,Zimmerman2024}. Therefore, prompt X-ray and subsequent cooling emission probe both the fastest ejecta and the immediate CSM, particularly in energetic, broad-lined Type~Ic supernovae \citep[SNe~Ic-BL;][]{Woosley2006}.

Such prompt emission is rarely caught because it fades quickly. Before the launch of the \textit{Einstein Probe} (EP) mission \citep{Yuan2022}, the most prominent SBO candidates from stripped-envelope progenitors were GRB~060218/SN~2006aj and XRT~080109/SN~2008D.
The X-ray emission of GRB~060218 shows a thermal component superposed on dominant nonthermal emission \citep{Campana2006,Waxman2007} and associated with the Type~Ic-BL SN~2006aj, whereas XRT~080109 is shorter, less energetic, and associated with the Type~Ib SN~2008D \citep{Soderberg2008,Modjaz2009}. Their prompt X-ray emission has been interpreted as breakout from the stellar surface \citep{Chevalier2008}, through an optically thick wind or extended CSM \citep{Campana2006,Waxman2007,Balberg2011,Svirski2014,Svirski2014Spectrum,Irwin2025GRB}, or from a choked-jet cocoon \citep{Nakar2015}.
More recently, the EP mission substantially expands the sample of fast X-ray transients associated with SNe~Ic-BL, revealing a wide range of prompt and afterglow properties. For example,
EP240801a/XRF~240801B and EP250304a/SN~2025fhm show clear evidence for relativistic jets \citep{Jiang2025,Cotter2026,Song2026,vanHoof2026}, while the multi-wavelength emission of EP240414a/SN~2024gsa and EP250108a/SN~2025kg is attributed to weak or choked jets, cocoon emission, and CSM interaction \citep{Bright2025,Eyles-Ferris2025,Hamidani2025,Li2025,Rastinejad2025,RomanAguilar2025,Srinivasaragavan2025,Sun2025,vanDalen2025,Zheng2025,Zhu2025}. In EP250827b/SN~2025wkm, the emission is instead modeled with long-lived central-engine winds interacting with extended CSM \citep{Srinivasaragavan2026}.

This diversity is further highlighted by EP260321a/SN~2026gzf ($z\simeq0.0343$), which exhibited a smooth thermal X-ray flash lasting $\sim10^3$~s with a modest temperature decrease, followed by a luminous blue optical excess during the first day \citep{Chen2026,Yuan2026}. Several studies have interpreted the prompt X-ray emission as SBO from the CSM around the progenitor \citep{Dai2026,Hu2026,Li2026,Suzuki2026,Yuan2026,Zhu2026}, while others have invoked weak or choked jet breakout \citep{Martin-Carrillo2026,O'Connor2026} in view of the absence of a bright relativistic afterglow in late-time X-ray and radio observations \citep{O'Connor2026,Rastinejad2026}. However, these studies have not simultaneously fitted the prompt X-ray and early optical data within a single self-consistent model, even though both emission components may originate from the same SBO and cooling process \citep[e.g.,][]{Nakar2010}. Although this continuous evolution has been studied theoretically, such simultaneous fits have rarely been performed. EP260321a therefore provides a direct test of whether one dynamical and radiative model can explain both phases.

In this paper, we first analyze the X-ray duration, luminosity, and temperature evolution of EP260321a in Section~\ref{sec:constraints} to assess whether photon diffusion or the equal-arrival-time surface (EATS) effect governs the observed timescale, as well as the cooling condition required for the early optical rise.
In Section~\ref{sec:model}, we present a semi-analytical model of SBO and cooling in compact CSM, which follows radiative diffusion through the shocked CSM and ejecta, then fit this model to the X-ray and optical data. Finally, in Section~\ref{sec:discussion}, we compare our results with previous interpretations and discuss the implications for the circumstellar environment and progenitor mass loss.

\section{Characteristics of the SBO Emission}
\label{sec:constraints}

\subsection{X-Ray Duration and Equivalent Emitting Area}
EP260321a was observed by the Wide-field X-ray Telescope (WXT) and Follow-up X-ray Telescope (FXT) aboard EP. 
Its time-resolved spectra (fitted over $0.4$--$2.0$~keV for WXT and $0.3$--$2.0$~keV for FXT) are well described by an absorbed blackbody throughout the burst, with the color temperature $k_{\mathrm B}T_{\rm col}$ decreasing from $\sim0.135$ to $0.110$~keV during the decay. From these blackbody fits, the $0.3$--$10$~keV luminosity rises to a peak of $1.0^{+0.3}_{-0.3}\times10^{45}\ {\rm erg\,s^{-1}}$ at $t_{\rm pk}=690\pm60$~s after the X-ray onset $T_0$ defined by \citet{Yuan2026}, with a duration of $t_{90}\simeq1750$~s and a total $0.3$--$10$~keV radiated energy of $\simeq8.7^{+0.6}_{-0.6}\times10^{47}$~erg \citep{Yuan2026}. For a blackbody spectrum, the fraction of the bolometric luminosity in the observed $0.3$--$10$~keV band is\footnote{A Wien-like spectrum can also resemble a blackbody near the spectral peak within the limited X-ray band, so we adopt a blackbody spectrum for simplicity.}
\begin{equation}
\Phi_X(T_{\rm col})=
\frac{15}{\pi^4}
\int_{0.3(1+z)/(k_{\mathrm B}T_{\rm col})}^{10(1+z)/(k_{\mathrm B}T_{\rm col})}
\frac{x^3}{e^x-1}\,dx,
\end{equation}
where $k_{\mathrm B}$ is the Boltzmann constant. The X-ray luminosity and color temperature define an equivalent blackbody radius,
\begin{equation}
R_{\rm BB}=
\left[
\frac{L_{X}}
{4\pi\sigma_{\rm SB}T_{\rm col}^{4}\Phi_X(T_{\rm col})}
\right]^{1/2},
\end{equation}
where $\sigma_{\rm SB}$ is the Stefan--Boltzmann constant. At the WXT peak, where $k_{\mathrm B}T_{\rm col}\simeq0.136^{+0.014}_{-0.012}$~keV and $\Phi_X\simeq0.762^{+0.043}_{-0.047}$, the inferred bolometric luminosity and equivalent blackbody radius are $L_{\rm pk} \simeq 1.31^{+0.40}_{-0.40}\times10^{45}\ {\rm erg\,s^{-1}}$ and $R_{\rm BB} \simeq 5.4^{+1.5}_{-1.4}\times10^{11}\ {\rm cm} \simeq 7.8^{+2.2}_{-2.0}\,R_\odot$. 
The corresponding light-crossing time, $R_{\mathrm{BB}}/c\simeq18$~s, is much shorter than the rest-frame rise time $t_{\mathrm{pk}}/(1+z)$ and duration $t_{90}/(1+z)$. For an approximately blackbody spectrum, $R_{\mathrm{BB}}$ and the photospheric radius $R_{\mathrm{ph}}$ are related by
\begin{equation}
R_{\rm BB}
= R_{\rm ph}
\frac{\mathcal{C}_A^{1/2}}{f_{\rm col}^{2}},
\end{equation}
where $\mathcal C_A$ is the EATS area factor (Appendix~\ref{app:eats_area}) and $f_{\rm col}= T_{\rm col}/T_{\rm eff}$ is the color correction factor  (Appendix~\ref{app:temperature_evolution}), with $T_{\rm eff}$ being the effective temperature. However, these two factors are degenerate in a blackbody fit, and separating them requires modeling the shock dynamics and radiation thermalization.

\subsection{Characteristic Breakout Scales}
\label{subsec:breakout_scales}
For the SBO interpretation of EP260321a, the characteristic breakout scales can be estimated from its X-ray duration, peak luminosity, and color temperature without requiring a detailed ejecta or CSM density profile. Specifically, as a radiation-mediated shock with adiabatic index $\gamma=4/3$ approaches the CSM edge at $R_{\rm csm}$, the postshock radiation energy density is $e_{\rm rad,fs}=18\rho_{\rm fs}v_{\rm fs}^{2}/7$, where $\rho_{\rm fs}$ and  $v_{\rm fs}$ are the upstream CSM density and the velocity of the forward shock, respectively. The rest-frame X-ray rise time is determined by the diffusion timescale $t_{\rm diff}\sim t_{\rm pk}/(1+z)\sim3c/(\kappa \rho_{\rm fs} v_{\rm fs}^2)$, and the peak luminosity at $R_{\rm ph}\simeq R_{\rm csm}$ satisfies $L_{\rm pk}/\mathcal C_A\sim24\pi R_{\rm csm}^{2}\rho_{\rm fs}v_{\rm fs}^{3}/7$. The shock velocity and CSM radius can then be estimated as
\begin{subequations}
\label{eq:breakout_scales}
\begin{flalign}
& v_{\rm fs} \simeq
\frac{7\kappa\sigma_{\rm SB}T_{\rm col}^{4}
 t_{\rm pk}}
{18c f_{\rm col}^{4}}
\notag&&\\[2pt]
&\simeq 0.09\,
\Bigl(\frac{k_{\mathrm B}T_{\rm col}}{0.14\ {\rm keV}}\Bigr)^4
\Bigl(\frac{f_{\rm col}}{4}\Bigr)^{-4}
\Bigl(\frac{t_{\rm pk}}{700\ {\rm s}}\Bigr)c,&&
\\[6pt]
& R_{\rm csm} \simeq
\Bigl(\frac{L_{\rm pk}f_{\rm col}^{4}}
{4\pi\mathcal C_A\sigma_{\rm SB}T_{\rm col}^{4}}\Bigr)^{1/2}
\notag&&\\[2pt]
&\simeq 103\,\mathcal C_A^{-1/2}
\Bigl(\frac{L_{\rm pk}}{10^{45}\ {\rm erg\,s^{-1}}}\Bigr)^{1/2}
\Bigl(\frac{k_{\mathrm B}T_{\rm col}}{0.14\ {\rm keV}}\Bigr)^{-2}
\Bigl(\frac{f_{\rm col}}{4}\Bigr)^2
R_\odot,&&\label{eq:r_csm_est}
\end{flalign}
\end{subequations}
where $\kappa=0.2\,\mathrm{cm^2\,g^{-1}}$ is the electron-scattering opacity.

If $t_{\rm l}=R_{\rm csm}/c>t_{\rm diff}$, the EATS effect can dominate the X-ray duration. As derived in Appendix~\ref{app:eats_area}, for an idealized pulse, 
the radiation received near peak comes from a polar cap with an EATS area factor $\mathcal C_A\gtrsim(t_{\rm diff}/t_{\rm l})^2$. This requires a blackbody radius $R_{\rm BB}=R_{\rm csm}\mathcal{C}_A^{1/2}/f_{\rm col}^2 > c\,t_{\rm diff}/f_{\rm col}^2$, or equivalently $t_{\rm l}\mathcal{C}_A^{1/2}/t_{\rm diff} > 1$. However, 
Equation~(\ref{eq:r_csm_est}) gives
\begin{equation}
\begin{aligned}
&\frac{t_{\rm l}\mathcal C_A^{1/2}}{t_{\rm diff}}
=\frac{R_{\rm BB}f_{\rm col}^2}{c\,t_{\rm diff}}
\simeq0.35
\left(\frac{L_{\rm pk}}
{10^{45}\ {\rm erg\,s^{-1}}}\right)^{1/2}
\\
&\quad\times
\left(\frac{k_{\mathrm B}T_{\rm col}}
{0.14\ {\rm keV}}\right)^{-2}
\left(\frac{f_{\rm col}}{4}\right)^2
\left(\frac{t_{\rm pk}}{700\ {\rm s}}\right)^{-1} < 1,
\end{aligned}
\end{equation}
which suggests the X-ray duration of EP260321a is governed by diffusion rather than the EATS effect unless $f_{\mathrm{col}}\gtrsim 6$.

\subsection{Cooling Condition for the Early Optical Rise}
An early optical bump was detected $\sim 40$~min after $T_0$ and brightened over the first several hours after the prompt X-ray emission had faded \citep{Chen2026,Yuan2026}. For a blackbody spectrum, the monochromatic optical luminosity at rest-frame frequency $\nu$ evolves with logarithmic slope
\begin{equation}
\frac{d\ln L_{\nu,\mathrm{opt}}}{d\ln t}
= -p + q\left(4 - \frac{x}{1-e^{-x}}\right),
\label{eq:optical_slope}
\end{equation}
where $p = -d\ln L_{\mathrm{bol}}/d\ln t$, $q = -d\ln T_{\mathrm{col}}/d\ln t$, $x = h\nu/(k_{\mathrm B}T_{\mathrm{col}})$, and $h$ is the Planck constant. At early times when $k_{\mathrm B}T_{\mathrm{col}} \gg h\nu$, the optical band lies on the Rayleigh--Jeans tail ($L_{\nu,\mathrm{opt}}\propto L_{\mathrm{bol}}T_{\mathrm{col}}^{-3}$) and Equation~(\ref{eq:optical_slope}) reduces to $d\ln L_{\nu,\mathrm{opt}}/d\ln t \approx 3q - p$. The optical flux can thus rise even as the bolometric luminosity declines, provided that the spectrum softens fast enough ($3q > p$). Describing the transition from the prompt X-ray emission to the early optical bump therefore requires following the evolution of both $L_{\mathrm{bol}}$ and $T_{\mathrm{col}}$.

\section{Shock dynamics and fits of the multi-wavelength data}
\label{sec:model}
The small breakout radius inferred in Section~\ref{sec:constraints} points to SBO from dense, compact CSM. Here we develop a semi-analytical model for the breakout and cooling emission and fit it to the X-ray and optical data, which constrains the ejecta and CSM properties.
\begin{figure*}[t]
 \centering
 \includegraphics[width=\textwidth]{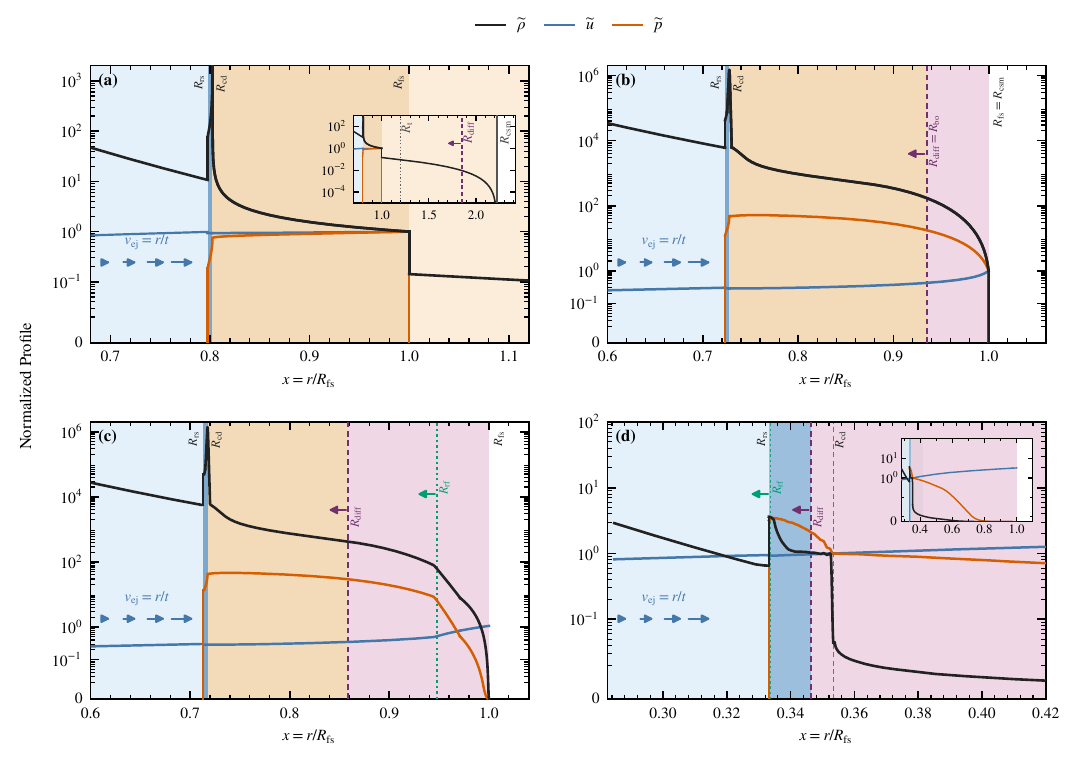}
 \caption{Schematic of the evolution of shock dynamics with normalized profiles. Black, blue, and orange curves denote density, velocity, and pressure, respectively. Blue and orange backgrounds mark the ejecta and CSM, respectively, with darker shades for shocked material.
 Pink shading marks the diffusion zone between $R_{\rm diff}$ and the outer material edge in panels (b)--(d). White denotes vacuum.
 (a) The self-similar phase \citep{Chevalier1982} before breakout.  (b) Radiation begins to diffuse
 outward from $R_{\rm diff}$ as the forward shock approaches the outer
 CSM edge. When the forward shock reaches $R_{\mathrm{csm}}$ at $t=t_{\mathrm{csm}}$, the diffusion front lies at $R_{\mathrm{diff}}=R_{\mathrm{bo}}$ as defined in Section~\ref{subsec:interaction_dynamics}. (c) After SBO from the CSM, the rarefaction front
 $R_{\rm rf}$ and diffusion front $R_{\rm diff}$ recede through the shocked CSM.
 (d) Later stage when $R_{\rm rs}<R_{\rm diff}<R_{\rm cd}$, with the inset showing the full radial structure. }
 \label{fig:schematic}
\end{figure*}

\subsection{Density Profile and Interaction Dynamics} \label{subsec:interaction_dynamics}
After SBO at the progenitor surface, the ejecta approach homologous expansion at roughly twice the progenitor radius. The homologously expanding ejecta follow a broken power-law profile given by \citep{Chevalier1989,Matzner1999}
\begin{equation}
 \rho_{\rm ej}(v,t)=
 \zeta_\rho\dfrac{M_{\rm ej}}{v_{\rm br}^{3}t^{3}}
 \begin{cases}
 \left(\dfrac{v}{v_{\rm br}}\right)^{-\delta},&v<v_{\rm br},\\[5pt]
 \left(\dfrac{v}{v_{\rm br}}\right)^{-m},&v\geq v_{\rm br},
 \end{cases}
\end{equation}
where $t$ is the time since SN expansion, and $0\leq\delta<3$ and $m>6$ are the power-law indices of the inner and outer ejecta profiles, respectively.
For ejecta mass $M_{\rm ej}$ and kinetic energy $E_{\rm SN}$, mass and energy conservation give
$\zeta_\rho=(m-3)(3-\delta)/[4\pi(m-\delta)]$ and
$v_{\rm br}=\zeta_v(E_{\rm SN}/M_{\rm ej})^{1/2}$ with
$\zeta_v=\{2(5-\delta)(m-5)/[(3-\delta)(m-3)]\}^{1/2}$. 

A short episode of mass loss before core collapse can expand the outer layers of a stripped progenitor or drive a dense outflow \citep{Quataert2016, Fuller2018,Leung2021,Wu2022Wave,Wu2022}. For an extended envelope or CSM around a compact core, hydrostatic balance gives a power-law profile well below the edge with a steeper decline near the edge. We adopt this form for CSM of outer radius $R_{\rm csm}$ as \citep{Irwin2025}
\begin{equation}
 \rho_{\rm csm}(r)=\rho_0
 \begin{cases}
 \left(\dfrac{r}{R_{\rm csm}}\right)^{-s},
 &0<r\leq R_{\rm t},\\[5pt]
 \left(\dfrac{R_{\rm csm}-r}
 {\Lambda R_{\rm csm}}\right)^n,
 &R_{\rm t}<r\leq R_{\rm csm},
 \end{cases}
\end{equation}
where $0<s<3$ and $n>0$ are the density indices of the inner and outer CSM, and $R_{\rm t}=[s/(s+n)]R_{\rm csm}$ is the transition radius. Here, $\Lambda=(n/s)(1+n/s)^{-(1+s/n)}$ ensures continuity of $\rho_{\rm csm}$ and its derivative at $R_{\rm t}$. The characteristic density is $\rho_0=M_{\rm csm}/(4\pi R_{\rm csm}^3\mathcal{I})$, where $\mathcal{I}\left(n,s\right)=
 \int_{0}^{s/(s+n)} x^{2-s}\,dx
 + \Lambda^{-n}
 \int_{s/(s+n)}^{1} (1-x)^n x^{2}\,dx$.

Initially, as the ejecta sweep into the CSM, a forward shock at $R_{\rm fs}$ propagates into the CSM while a reverse shock at $R_{\rm rs}$ recedes into the ejecta, with the two shocked regions separated by a contact discontinuity at $R_{\rm cd}$ (Figure~\ref{fig:schematic}(a)). At early times, the shocked region can be approximated by a thin shell ($R_{\rm fs}-R_{\rm rs}\ll R_{\rm fs}$, with $R_{\rm fs}\sim R_{\rm cd}\sim R_{\rm rs}$). We adopt a single characteristic radius $R_{\rm sh}$ to describe its dynamics.  The upstream CSM velocity is neglected relative to the shock velocity,
so the velocity relative to the shell is $\dot R_{\rm sh}$. The homologously expanding ejecta at the same radius move with velocity
$R_{\rm sh}/t$, and their velocity relative to the shell is therefore
$R_{\rm sh}/t-\dot R_{\rm sh}$. In the thin-shell limit, where we neglect the small fractional thickness of the shocked region and drop the associated order-unity differences in the jump conditions, equating the upstream ram pressures gives
\begin{align}
D R_{\rm sh}^{-s}\dot R_{\rm sh}^{2}
&=\zeta_\rho M_{\rm ej}v_{\rm br}^{m-3}
 t^{m-3}R_{\rm sh}^{-m}
\left(
\frac{R_{\rm sh}}{t}-\dot R_{\rm sh}
\right)^2,
\end{align}
where $\rho_{\rm csm}=D r^{-s}$ and $D=\rho_0R_{\rm csm}^{s}
=M_{\rm csm}/
(4\pi\mathcal{I}R_{\rm csm}^{3-s})$. For a power-law solution with $\dot{R}_{\rm sh}=\alpha R_{\rm sh}/t$, matching the temporal exponents requires $\alpha=(m-3)/(m-s)$. The resulting solution is normalized as
\begin{align}
R_{\rm sh}(t)
&=
\left[
\frac{
4\pi(3-s)^2\zeta_\rho\mathcal{I}M_{\rm ej}
v_{\rm br}^{m-3}R_{\rm csm}^{3-s}}
{(m-3)^2M_{\rm csm}}
\right]^{1/(m-s)}
t^\alpha.
\label{eq:r_sh_thin}
\end{align}

Within the $r^{-s}$ profile, the swept-up CSM mass is $M_{\rm sh,csm} = 4\pi/(3-s) D R_{\rm sh}^{3-s}$ \citep{Chevalier1982,Chevalier2003},
 and the corresponding swept-up ejecta mass is
\begin{equation}
M_{\rm sh,ej}=4\pi\int_{R_{\rm sh}/t}^{\infty} \rho_{\rm ej}t^3v^2\,dv
 =\frac{m-3}{3-s}M_{\rm sh,csm}.
\end{equation}
At this stage, radiative losses are negligible, so the total energy deposited in the shocked shell equals the kinetic energy initially carried by the processed outer ejecta,
$E_{\rm sh}=2\pi\int_{R_{\rm sh}/t}^{\infty}
 \rho_{\rm ej}t^3v^4\,dv
 =(m-s)/[2(m-5)]\, M_{\rm sh}\dot R_{\rm sh}^{\,2}$,
where $M_{\rm sh}=M_{\rm sh,csm}+M_{\rm sh,ej}$ is the total mass of the shocked shell. The bulk kinetic energy of the shell is
$ E_{\rm kin}=
 M_{\rm sh}\dot R_{\rm sh}^{\,2}/2$,
and therefore its internal energy is
$ E_{\rm int}=E_{\rm sh}-E_{\rm kin}=(5-s)/[2(m-5)]\,M_{\rm sh}\dot R_{\rm sh}^{\,2}$. 
The solutions above are valid only as long as the reverse shock remains in the outer ejecta, which requires
$M_{\rm sh,ej}<(3-\delta)/(m-\delta)M_{\rm ej}$.

Equation~(\ref{eq:r_sh_thin}) applies only when the interaction is well described by a thin shell, i.e., up to the radius at $R_{\rm t}$. Once the forward shock reaches $R_{\rm t}$ at $t_{\rm t}$, it accelerates as the CSM density falls toward the outer boundary and is treated separately from the bulk of the shocked material at $R_{\rm rs}\sim R_{\rm cd}$. For $R_{\rm fs}\simeq R_{\rm csm}$, the density and velocity of the forward shock are described by a self-similar acceleration solution in the planar limit \citep[hereafter \citetalias{Sakurai1960}]{Sakurai1960} as
$\rho(\Delta R_{\rm fs})=\rho_{\rm t}(\Delta R_{\rm fs}/\Delta R_{\rm t})^n$
and
$\dot R_{\rm fs}(\Delta R_{\rm fs})=v_{\rm t}(\Delta R_{\rm fs}/\Delta R_{\rm t})^{-\mu n}$,
where $\rho_{\rm t} = M_{\rm csm}/\left(4\pi{\mathcal{I} R_{\rm t}^{s}R_{\rm csm}^{3-s} }\right)$,
$\Delta R_{\rm fs}=
R_{\rm csm}-R_{\rm fs}$, $\Delta R_{\rm t}=R_{\rm csm}-R_{\rm t}$ and $\mu=-d\ln\dot R_{\rm fs}/d\ln\rho\simeq0.19$ is the exponent depending only weakly on $n$ that relates the shock velocity to the upstream density for a radiation-dominated shock. Integrating
$d(\Delta R_{\rm fs})/dt=-\dot R_{\rm fs}$ gives
\begin{subequations}
\begin{align}
 R_{\rm fs}(t)
 &=R_{\rm csm}
 -\Delta R_{\rm t}
 \left[
 1-\frac{(1+\mu n)v_{\rm t}}{\Delta R_{\rm t}}(t-t_{\rm t})
 \right]^{1/(1+\mu n)},\\[-2pt]
 \dot R_{\rm fs}(t)
 &=v_{\rm t}
 \left[
 1-\frac{(1+\mu n)v_{\rm t}}{\Delta R_{\rm t}}(t-t_{\rm t})
 \right]^{-\mu n/(1+\mu n)} ,
\end{align}
\end{subequations}
where $ v_{\rm t}=\dot R_{\rm fs}(t_{\rm t})
 =\zeta_{\rm t}E_{\rm SN}^{1/2}
 M_{\rm ej}^{-(m-5)/[2(m-3)]}\allowbreak
 M_{\rm csm}^{-1/(m-3)}$
with
\begin{equation}
\zeta_{\rm t} =\frac{m-3}{m-s}
\left[
\frac{4\pi\zeta_\rho(3-s)^2}{(m-3)^2}
\left(\frac{s+n}{s}\right)^{3-s}\mathcal{I}
\right]^{1/(m-3)}\zeta_v.
\end{equation}
As the forward shock approaches the CSM edge, radiative leakage begins when the optical depth ahead of the forward shock drops to $\tau\sim c/v_{\rm fs}$, allowing photons to diffuse outward from the diffusion front at $R_{\rm diff}$ where the diffusion time to the surface is comparable to the expansion time. Then, as shown in Figure~\ref{fig:schematic}(b), the time at which the forward shock reaches the CSM edge
is
\begin{equation}
 \begin{aligned}
 t_{\rm csm}
 &=t_{\rm t}+\int_0^{\Delta R_{\rm t}}
 \frac{d\Delta R_{\rm fs}}{\dot R_{\rm fs}(\Delta R_{\rm fs})}=\frac{R_{\rm csm}}{v_{\rm t}}
 \frac{\alpha s+n/(1+\mu n)}{s+n}
 .
 \end{aligned}
\end{equation}
At this time, the mass shell at the diffusion front is the breakout shell, with radius $R_{\rm bo}=R_{\rm diff}(t_{\rm csm})$.

\subsection{Bolometric Luminosity and Color Temperature}
Once the forward shock breaks out of the CSM, a rarefaction wave propagates inward through the shocked region. As the shocked gas expands and cools, the diffusion front recedes into deeper shells, releasing the stored internal energy. For $m=10$, $\delta=0$, $s=2$, and $n=3$, the analytical relations in Appendix~\ref{app:luminosity} give the characteristic breakout luminosity 
\begin{equation}
\begin{aligned}
L_{\rm bo}\sim{}&1.5\times10^{45}
\Bigl(\frac{E_{\rm SN}}{10^{51}\ {\rm erg}}\Bigr)^{1.307}
\Bigl(\frac{M_{\rm ej}}{M_\odot}\Bigr)^{-0.934}
\\[-2pt]
&\times
\Bigl(\frac{M_{\rm csm}}{10^{-4}M_\odot}\Bigr)^{0.241}
\Bigl(\frac{R_{\rm csm}}{100R_\odot}\Bigr)^{-0.228}\ {\rm erg\,s^{-1}}.
\end{aligned}
\end{equation}
Immediately after breakout, the outer shocked shell expands in a nearly planar geometry and the bolometric luminosity decays as $L\propto \hat{t}^{-4/3}$ (where $\hat{t}=t-t_{\rm csm}$) with a weak logarithmic
correction \citep{Faran2019}. 
Once spherical expansion begins at $t_{\mathrm{sph}}$, the diffusion front continues to recede through the shocked CSM until it crosses the contact discontinuity at $t_{\mathrm{cd}}$. The escaping radiation then consumes the thermal reservoir of the shocked ejecta until the diffusion front reaches the reverse shock at $t_{\mathrm{rs}}$, beyond which the light curve enters the cooling tail of the remaining interior radiation (see Appendix~\ref{app:luminosity} for detailed derivations).

The radiation behind the shock departs from local thermodynamic equilibrium (LTE) if photon production is insufficient, making the SBO spectrum sensitive to free--free emission and Comptonization \citep{Katz2010,Nakar2010,
Sapir2013,Sapir2014,Faran2019,Ioka2019,Ito2020b,Levinson2020,Irwin2025}.\footnote{The spectrum can be further reshaped by
frequency-dependent opacity near the breakout shell \citep{Morag2026} and by
transmission through exterior photoionized gas \citep{Margalit2022Interaction,Wasserman2025,Govreen-Segal2026}.}   
This photon deficit can be characterized by a thermal coupling parameter as
\begin{equation}
\begin{aligned}
\eta_{\mathrm{bo}}\simeq{}&
8.4
\left(\frac{E_{\mathrm{SN}}}{10^{51}\,\mathrm{erg}}\right)^{2.15}
\left(\frac{M_{\mathrm{ej}}}{M_\odot}\right)^{-1.54}
\\
&\times
\left(\frac{M_{\mathrm{csm}}}{10^{-4}M_\odot}\right)^{-0.045}
\left(\frac{R_{\mathrm{csm}}}{100R_\odot}\right)^{-1.02}.
\end{aligned}
\end{equation}
Since $\eta_{\mathrm{bo}}>1$, the color temperature at breakout is estimated as
\begin{equation}
\begin{aligned}
&k_{\mathrm B}T_{\mathrm{col,bo}}\simeq0.15
\Bigl(\frac{E_{\mathrm{SN}}}{10^{51}\,\mathrm{erg}}\Bigr)^{0.182}
\Bigl(\frac{M_{\mathrm{ej}}}{M_\odot}\Bigr)^{-0.130}
\\
&\quad\times
\Bigl(\frac{M_{\mathrm{csm}}}{10^{-4}M_\odot}\Bigr)^{0.061}
\Bigl(\frac{R_{\mathrm{csm}}}{100R_\odot}\Bigr)^{-0.476}
\,\mathrm{keV}.
\end{aligned}
\end{equation}
After breakout, $T_{\mathrm{col}}$ is estimated from the ratio of the escaping energy flux to the photon number flux (Appendix~\ref{app:temperature_evolution}) and used with $L_{\mathrm{bol}}$ to calculate the X-ray and optical light curves.

\begin{figure*}[t]
 \centering
 \includegraphics[width=\textwidth]{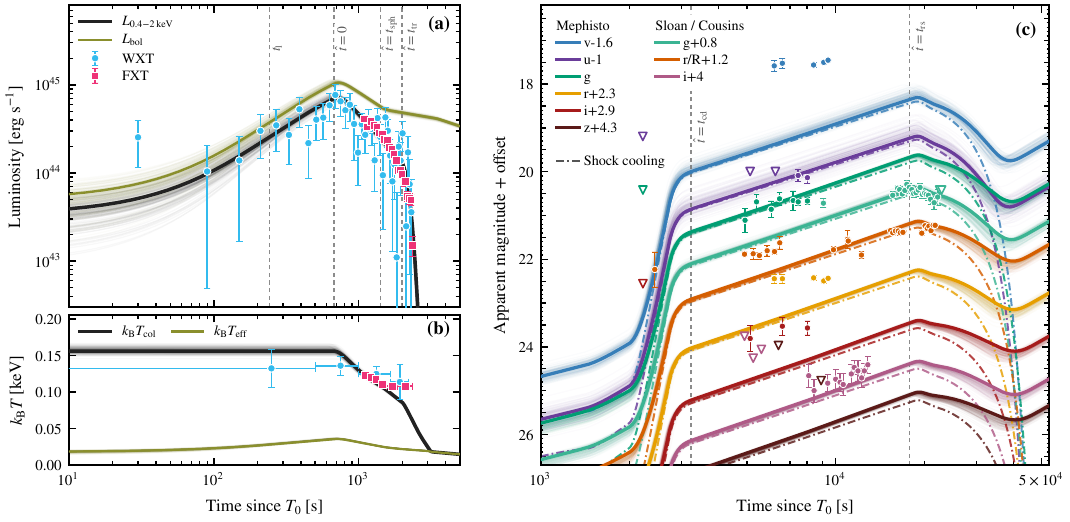}
\caption{Comparison of the model with the X-ray and optical observations of EP260321a/SN~2026gzf. Thick lines show the model curves, and thin lines correspond to posterior samples.
Vertical dashed lines mark the light-crossing timescale and characteristic epochs.
 (a) X-ray luminosity in the $0.4$--$2$~keV band and bolometric luminosity, with X-ray data from \citet{Yuan2026}.
 (b) Color and photospheric effective temperatures.
 (c) Early optical light curves compared with observations \citep{Chen2026,Yuan2026}.
 }
 \label{fig:model_fit}
\end{figure*}

\subsection{Fits to the X-Ray and Optical Data of EP260321a/SN~2026gzf}
To constrain the ejecta and CSM properties, we fit the X-ray light curve and temperature evolution of EP260321a together with both the early and late-time optical photometry of SN~2026gzf
using Markov chain Monte Carlo sampling with \texttt{emcee} \citep{ForemanMackey2013}.  The SBO and cooling emission is modeled as described in Appendices~\ref{app:luminosity} and~\ref{app:temperature_evolution}, while the radioactive $^{56}\mathrm{Ni}$-powered SN component is computed with \texttt{TransFit} \citep{Liu2025}. These two components share the explosion energy $E_{\mathrm{SN}}$, ejecta mass $M_{\mathrm{ej}}$, and the power-law indices of the inner and outer ejecta ($\delta$ and $m$).
The log-likelihood is $\ln\Pi=-(1/2)\sum_i\left[(O_i-M_i)^2/\sigma_i^2+\ln(2\pi\sigma_i^2)\right]$,
where $O_i$, $M_i$, and $\sigma_i$ denote the observed value, model prediction, and uncertainty, respectively, for each data point across the X-ray luminosity, temperature, and optical photometry. 
For the optical photometry, we sum the shock cooling and $^{56}\mathrm{Ni}$-powered flux densities and integrate over each filter passband to obtain the band-averaged flux density $F_\nu$, which is converted to an apparent AB magnitude via $m_{\mathrm{AB}}=-2.5\log_{10}(F_\nu/\mathrm{erg\,s^{-1}\,cm^{-2}\,Hz^{-1}})-48.6$.

We run \texttt{emcee} with 192 walkers for 10,000 steps, discarding the first 2000 steps as burn-in (see Figure~\ref{fig:posterior} in Appendix~\ref{app:posterior} for the corner plot of the parameters related to the early emission).
\begin{table}
\centering
\caption{Priors and Posteriors of the Model Parameters}
\label{tab:priors_posteriors}
\small
\setlength{\tabcolsep}{2.5pt}
\begin{tabular}{@{}lccc@{}}
\hline\hline
Parameter & Prior & Allowed Range & Posteriors\\
\hline
$\log_{10}[E_{\rm SN}/(10^{51}\,\mathrm{erg})]$ & \multirow{8}{*}{Flat} & $[-1,1]$ & $0.31_{-0.10}^{+0.13}$\\
$\log_{10}(M_{\rm ej}/M_\odot)$ &  & $[-1,1]$ & $0.139_{-0.125}^{+0.175}$\\
$\log_{10}(M_{\rm csm}/M_\odot)$ &  & $[-5,0]$ & $-4.39_{-0.04}^{+0.04}$\\
$R_{\rm csm}/R_\odot$ &  & $[50,1000]$ & $98.52_{-1.74}^{+1.82}$\\
$s$ &  & $[0,3]$ & $2.59_{-0.03}^{+0.03}$\\
$n$ &  & $[0,3]$ & $2.33_{-0.15}^{+0.15}$\\
$m$ &  & $[6,12]$ & $10.09_{-0.57}^{+0.69}$\\
$\delta$ &  & $[0,3]$ & $1.18_{-0.70}^{+0.73}$\\
\hline
\end{tabular}
\end{table}
Table~\ref{tab:priors_posteriors} summarizes the model parameters related to the early emission, and
Figure~\ref{fig:model_fit} compares the fit results with the observations. The fit tightly constrains the CSM radius to $R_{\mathrm{csm}}\simeq99\,R_\odot$, consistent with the estimate in Section~\ref{subsec:breakout_scales}, and favors a small CSM mass of $M_{\mathrm{csm}}\simeq4.0\times10^{-5}\,M_\odot$.
For the ejecta, we obtain $E_{\mathrm{SN}}\simeq2.1\times10^{51}\,\mathrm{erg}$, $M_{\mathrm{ej}}\simeq1.4\,M_\odot$, and $m\simeq10.1$. 
Because $M_{\mathrm{csm}}\ll M_{\mathrm{ej}}$, the reverse shock remains in the outer ejecta ($v>v_{\mathrm{br}}$) during the SBO and cooling phases.
In this regime, the dynamics depend on $E_{\mathrm{SN}}$ and $M_{\mathrm{ej}}$ through the combination $E_{\mathrm{SN}}^{1/2}M_{\mathrm{ej}}^{-(m-5)/[2(m-3)]}$ (Section~\ref{subsec:interaction_dynamics}), so the early data leave $E_{\mathrm{SN}}$, $M_{\mathrm{ej}}$, and $m$ degenerate.
The late-time SN data provide an additional constraint on $E_{\rm SN}$ and $M_{\rm ej}$ through the bulk diffusion timescale $\propto M_{\mathrm{ej}}^{3/4}E_{\mathrm{SN}}^{-1/4}$.
However, $\delta=1.18_{-0.70}^{+0.73}$ remains poorly constrained because the SN light curve is insensitive to the inner ejecta profile and the early emission depends on $\delta$ only weakly through $\zeta_\rho$ and $\zeta_v$.

As shown in Figure~\ref{fig:model_fit}(a) and~(b), our model reproduces the rise, peak, and steep decay of the $0.4$--$2$~keV X-ray light curve together with the decrease of $k_{\mathrm B}T_{\mathrm{col}}$. At the peak of the modeled X-ray light curve, a blackbody fit to the EATS-integrated spectrum gives $k_{\mathrm B}T_{\mathrm{col}}\simeq0.155\,\mathrm{keV}$, compared with a photospheric effective temperature of $k_{\mathrm B}T_{\mathrm{eff}}\simeq0.036\,\mathrm{keV}$ (Figure~\ref{fig:model_fit}(b)). 
The resulting color correction is $f_{\mathrm{col,pk}}\simeq4.3$, below the value of $\sim6$ needed for the EATS effect to dominate (Section~\ref{subsec:breakout_scales}), indicating that the X-ray duration is governed by diffusion.
In the optical, the fit also matches the rising light curves after a few hours, but somewhat underpredicts the earliest optical emission in several bands (Figure~\ref{fig:model_fit}(c)). This deviation may arise from potential asymmetries in the CSM structure or from an additional component, such as a mildly relativistic cocoon driven by a choked jet. 

Over the SBO and cooling phases, integrating the modeled bolometric light curve gives a total radiated energy of $\sim 5.6\times10^{48}\,\mathrm{erg}$. As the reverse shock sweeps into the outer ejecta through $t_{\mathrm{rs}}$, the decelerated ejecta have a mass of $\int_{R_{\mathrm{rs}}/t}^{\infty} dM\simeq 1.9\times10^{-3}\,M_\odot$ and lose $(1/2)\int_{R_{\mathrm{rs}}/t}^{\infty}(v^2-\dot R_{\mathrm{rs}}^{\,2})\,dM\simeq 9.8\times10^{48}\,\mathrm{erg}$ of kinetic energy. About $60\%$ of this energy escapes as radiation while the remainder goes into accelerating the CSM and adiabatic expansion.

\section{Discussion}
\label{sec:discussion}
\subsection{Comparison with Previous Studies}
Previous studies of EP260321a infer larger CSM radii of  $\sim 300$--$600\,R_\odot$ \citep{Dai2026,Hu2026,Suzuki2026,Yuan2026,Zhu2026}, depending on how the X-ray timescale is interpreted \citep{Khatami2024,
Wasserman2026,Zhang2026}. At these larger CSM radii, the light-crossing time is comparable to the observed X-ray duration, so the EATS effect plays an important role. In particular, \citet{Hu2026} argue that an EATS-dominated LTE breakout in compact CSM would imply $R_{\rm csm}\sim 300\,R_\odot$ and a temperature of only $\sim 10$~eV. They instead model the X-ray emission with a non-LTE breakout followed by photon diffusion through extended unshocked CSM ($\sim 600\,R_\odot$). 
As shown in Section~\ref{subsec:breakout_scales}, however, radiative diffusion through the shocked shell rather than the EATS effect can govern the X-ray duration \citep{Balberg2011,
Haynie2021}, and moderate departures from LTE reproduce the observed temperature evolution even in compact CSM. Alternatively, \citet{Dai2026} attribute the X-ray rise to the light-crossing time in a slow LTE breakout from a dense shell, where the diffusion time is $\sim 10$~s across the thin breakout layer but several hours through the full shocked shell. We note that the steep postpeak X-ray decline toward the end of the FXT observations may be difficult to reproduce in such an optically thick LTE shell. Because the radiation is already thermalized, the temperature cannot decrease rapidly via non-LTE relaxation, while the bolometric luminosity declines gradually until the diffusion front crosses the full shell.
Some models also infer faster breakout shocks of $\sim 0.3$--$0.5c$ \citep{Li2026,Suzuki2026}. Specifically, \citet{Li2026} obtain a non-LTE forward shock ($\sim 0.5c$, $k_{\rm B}T\gtrsim 10$~keV) and attribute the soft X-rays to an LTE reverse shock ($\sim 0.07c$), whereas our slower forward shock ($\sim 0.1c$) produces the soft X-rays directly.

For the early optical emission, other models infer $M_{\rm csm}\sim 0.02$--$0.07\,M_\odot$ \citep{Chen2026,Dai2026,Martin-Carrillo2026,Rastinejad2026}. When such a massive, optically thick shell lies outside a breakout region, it would heavily absorb or reprocess the prompt soft X-rays unless the outer CSM is clumpy or highly aspherical. \citet{Dai2026} instead place an LTE breakout at the outer edge of a $0.06\,M_\odot$ shell and include only the shocked CSM in their cooling model. They note that a uniform lower-density non-LTE CSM shell cannot produce the early optical emission because of its low mass and short diffusion time. Meanwhile, \citet{Li2026} argue that the shocked wind and ejecta become optically thin before emerging from the $\sim 10^{14}$~cm scattering screen invoked to broaden the X-ray pulse, and therefore attribute the early optical emission to cooling of the unshocked ejecta. In our model, the reverse shock sweeps up a much larger ejecta mass, giving a longer diffusion timescale than that of the shocked CSM. As the diffusion front recedes, the internal energy of the shocked CSM and ejecta powers the optical emission over the first several hours.

\subsection{X-Ray Spectrum and Thermalization}
The X-ray spectra of EP260321a remain well fitted by a single blackbody throughout the burst \citep{Yuan2026}, without the power-law component seen in  GRB~060218 \citep{Campana2006}. In a strongly non-LTE SBO with $t_{\rm l} > t_{\rm diff}$, the EATS effect can superpose hot emission from high latitudes with much cooler or already thermalized emission near the line of sight to produce a broad or two-component spectrum \citep{Irwin2025GRB,Irwin2025Spectra}. For compact CSM, $t_{\rm l} < t_{\rm diff}$ keeps arrival-time mixing across latitudes weak.

In radiative transfer calculations for non-LTE shocks at $v_{\rm fs}\sim 0.1c$, free--free photons from deeper downstream shells upscatter to form a partially Comptonized turnover above a softer continuum \citep{Sapir2014,Ito2020b,Ito2020a}. Our analytical model evaluates the Comptonization factor $\xi$ (Appendix~\ref{app:temperature_evolution}) in the saturated limit before reabsorption \citep{Nakar2010,Sapir2013}. \citet{Irwin2025}, however, show that photons undergo too few scatterings in the breakout shell for Comptonization to saturate, leaving a flat ($L_\nu\propto\nu^0$) self-absorbed free--free spectrum rather than a Wien peak. Even in that unsaturated picture, the modest departure from LTE is consistent with Scenario~V close to the LTE limit (Scenario~IV) of \citet{Irwin2025Spectra}, so any flat continuum is narrow and hard to distinguish from an absorbed blackbody in the sparsely sampled WXT spectra that mainly cover the spectral turnover and high-energy cutoff. During the higher-count FXT decay, the diffusion front exposes denser shells approaching LTE ($f_{\rm col}\to 1$), so thermalization completes quickly and the spectrum relaxes toward a blackbody.

The inferred breakout scales depend only weakly on the Comptonization factor near peak. Even in the unsaturated limit where photon escape drives $\xi\to 1$ \citep{Faran2019,Irwin2025}, the steep non-LTE scaling $T_{\rm col}\propto v_{\rm fs}^8/\xi^2$ gives only $v_{\rm fs}\propto \xi^{1/4}$ for the observed $T_{\rm col}$. For the same peak luminosity and diffusion time, $R_{\rm csm}\propto \xi^{-1/8}$ (Equation~(\ref{eq:breakout_scales})) remains close to $\sim 100\,R_\odot$.

\subsection{Progenitor Mass Loss and CSM Geometry}
For a freely expanding spherical outflow with constant speed $v_w$ and
an inner radius much smaller than $R_{\rm csm}$, the characteristic
mass-loss timescale is
$t_{\rm w}\simeq R_{\rm csm}/v_w\simeq0.8\ {\rm d}\,(R_{\rm csm}/100R_\odot)
[v_w/(10^3\ {\rm km\,s^{-1}})]^{-1}$,
giving an average mass-loss rate of
\begin{equation}
 \begin{aligned}
\langle\dot M\rangle\simeq \frac{M_{\rm csm}}{t_{\rm w}}\simeq&
 4.5\times10^{-2}\ M_\odot\ {\rm yr^{-1}}
 \left(\frac{M_{\rm csm}}{10^{-4}M_\odot}\right)\\
 &\times
 \left(\frac{R_{\rm csm}}{100R_\odot}\right)^{-1}
 \left(\frac{v_w}{10^3\ {\rm km\,s^{-1}}}\right).
 \end{aligned}
\end{equation}
For the fiducial CSM mass and radius, outflow speeds of $100$--$1000\,\mathrm{km\,s^{-1}}$ give
$t_{\rm w}\simeq0.8$--$8$~days and
$\langle\dot M\rangle\simeq4.5\times10^{-3}$--$4.5\times10^{-2}
\,M_\odot\,\mathrm{yr^{-1}}$. The inferred inner density slope $s>2$ implies that $\dot M=4\pi r^2\rho_{\rm csm}v_w\propto r^{2-s}$ increased toward core collapse, consistent with wave-driven envelope heating during late nuclear burning \citep{Quataert2012,Fuller2018,Leung2021} or binary interaction \citep{Wu2022}, and possibly related to the pre-explosion variability reported by \citet{Chen2026}.

Finally, our model assumes spherical symmetry, whereas both the core-collapse explosion and late-stage mass loss can be aspherical. In later polarimetry of SN~2026gzf, the low continuum polarization is consistent with nearly spherical outer ejecta, and 
the \ion{Ca}{2} line polarization points to an asymmetric excitation structure \citep{Wen2026}. More generally, in an aspherical explosion or CSM, breakout occurs at different times and velocities across the surface, broadening the signal and introducing viewing-angle dependence \citep{Irwin2021,Khatami2026}. In particular, rapid binary mass transfer can concentrate outflows toward the orbital plane \citep{Wu2022,Lu2023}, so that in disk-like CSM soft X-rays could escape along lower-density polar directions while denser equatorial material contributes to the early optical emission.

\begin{acknowledgments}
We thank Ting-Wan Chen for sharing part of the early optical photometry of SN~2026gzf, and Jin-Ping Zhu and Liang-Duan Liu for helpful discussion on the model.
This work was supported by the National Natural Science Foundation of China (Grant No. 12393811), the National Key R\&D Program of China (Grant No. 2023YFA1608100), and the Strategic Priority Research Program of the Chinese Academy of Sciences (Grant No. XDB0550300). J.J. acknowledges support from the Japan Society for the Promotion of Science (JSPS) Grants-in-Aid for Scientific Research (KAKENHI) under Grant No. JP22K14069. G.L.W. acknowledges the use of OpenAI ChatGPT for assistance with code implementation, debugging, and edits to the table and equations, and of Google Gemini for English language polishing. All AI-assisted outputs were carefully reviewed and verified by the
authors, who take full responsibility for the content, accuracy, and integrity of this work.
\end{acknowledgments}

\appendix
\renewcommand{\theHequation}{\thesection.\arabic{equation}}

\section{Equal-Arrival-Time Surface
Effect}
\label{app:eats_area}
At a rest-frame arrival time $t$, photons received from a surface element at polar angle $\theta$ are emitted at $t'=t-(1-u)t_{\rm l}$, where $u=\cos\theta$ and $t_{\rm l}=R_{\rm ph}(t')/c$. Only elements with $0\leq u\leq1$ and $t'>0$ contribute to the observed flux. The emergent specific intensity has an angular dependence $\omega(u)$,
normalized by $2\int_0^1 \omega(u)u\,du=1$.
Since each unresolved surface element is weighted by both its projected area and angular intensity, the corresponding normalized angular kernel is
$\Psi(u)= 2\omega(u)u$, which satisfies
$\int_0^1\Psi(u)\,du=1$.\footnote{For the Eddington limb-darkening law adopted here,
$\omega(u)=3(u+2/3)/4$, which yields
$\Psi(u)=u+3u^2/2$ \citep{Chandr1960}.} The observed X-ray luminosity is \citep{Katz2012}
\begin{equation}
L_X(t)=\int_{\mathcal D(t)}
\Psi(u)L_{\rm src}(t')
\Phi_X[T_{\rm col}(t')]\,du, 
\end{equation}
where $\mathcal D(t)=\{u\in[0,1]\mid t'(u,t)>0\}$
and $L_{\rm src}(t')= 4\pi R_{\rm ph}^2(t')\,\sigma_{\rm SB}T_{\rm eff}^4(t')$ is the source bolometric luminosity of a surface element with $T_{\rm eff}$ being the effective temperature and $\sigma_{\rm SB}$ being the Stefan--Boltzmann constant.  Here $T_{\rm col}(t')$ is the local color temperature. The fitted temperature $T_{\rm fit}(t)$ is obtained by fitting the EATS-integrated spectrum with a single blackbody over the observed band. The corresponding equivalent projected area is defined by
$\mathcal{A}_{\rm eq}(t)
=
L_X(t)/
\{\sigma_{\rm SB}T_{\rm fit}^{4}(t)
 \Phi_X[T_{\rm fit}(t)]\}=4\pi R_{\rm BB}^{2}(t)$,
and the EATS area factor is defined as 
\begin{equation}
\begin{aligned}
\mathcal C_A(t)
&=
f_{\rm col}^{4}
\frac{\mathcal A_{\rm eq}(t)}{4\pi R_{\rm ph}^{2}}\\
&=
\frac{
f_{\rm col}^{4}
\displaystyle\int_{\mathcal D(t)}
\Psi(u)L_{\rm src}(t')
\Phi_X[T_{\rm col}(t')]\,du
}{
4\pi R_{\rm ph}^{2}\sigma_{\rm SB}
T_{\rm fit}^{4}(t)\Phi_X[T_{\rm fit}(t)]
}.
\end{aligned}
\end{equation}

A useful analytical limit arises for a component emitted over  $0<t'<t_{\rm h}$ with approximately constant $R_{\rm ph}$, $f_{\rm col}$, and $T_{\rm col}$. Because radiation arriving from different latitudes shares nearly the same spectral shape, EATS integration rescales the blackbody normalization without distorting the spectrum, so that $T_{\rm fit}(t)\simeq T_{\rm col}$. Geometrically, the active emission region first appears as a central polar cap and, depending on $t_{\rm h}/t_{\rm l}$, subsequently evolves into a propagating annulus or covers the entire visible hemisphere. With angular boundaries $u_- = \max\left(0, 1 - t/t_{\rm l}\right)$ and $u_+ = \min\left[1, 1 - (t - t_{\rm h})/t_{\rm l}\right]$, the EATS area factor reduces to
\begin{equation}
\begin{aligned}
 \mathcal C_A(t)
 &=\int_{u_-}^{u_+}\Psi(u)\,du\\[-2pt]
 &=\frac{1}{2}\left[(u_+^2+u_+^3)
 -(u_-^2+u_-^3)\right],
 \qquad u_+>u_- .
\end{aligned}
\end{equation}
For $t_{\rm h}/t_{\rm l}\ll1$ and $t_{\rm h}<t<t_{\rm l}$, this expression reduces to $\mathcal C_A\simeq(t_{\rm h}/t_{\rm l})[(1-t/t_{\rm l})+3(1-t/t_{\rm l})^2/2]$  and peaks at $\mathcal{C}_A>(t_{\rm h}/t_{\rm l})^2$ near $t\sim t_{\rm h}$. Conversely, for $t_{\rm h}\geq t_{\rm l}$, $\mathcal C_A$ reaches unity over $t_{\rm l}\leq t\leq t_{\rm h}$.

\section{Breakout Properties and Bolometric Luminosity}
\label{app:luminosity}
For convenience, we define $\hat t= t-t_{\rm csm}$ as the time since SBO. A mass shell with trajectory $R(y,\hat t)$ is labeled by its dimensionless mass coordinate
\begin{equation}
y=\frac{4\pi}{M_{\mathrm{bo}}}\int_{R(y,0)}^{R_{\mathrm{csm}}}
R'^2\rho(R',0)\,dR',
\end{equation}
where $M_{\mathrm{bo}}\simeq 4\pi R_{\mathrm{csm}}^2c/(\kappa v_{\mathrm{bo}})$ is the mass exterior to the breakout shell ($y=1$). As the forward shock accelerates toward the CSM edge, the gas behind it follows the planar, adiabatic similarity solution of \citetalias{Sakurai1960}. When the shock reaches $R_{\mathrm{csm}}$ at $\hat t=0$, the velocity, density, and pressure profiles of the shocked gas give the initial conditions for its self-similar expansion into vacuum. We use the same Lagrangian form to describe the evolution of each shocked shell before and after SBO. The trajectory of a shocked shell is continuous through SBO and given by
$
R(y,\hat t)=R_{\mathrm{csm}}
-\Delta R_{\mathrm{bo}}\,y^{1/(n+1)}\mathcal R(\Xi) 
$, where $\mathcal R(\Xi)=[R_{\mathrm{csm}}-R(y,\hat t)]/[R_{\mathrm{csm}}-R(y,0)]$, $\Delta R_{\mathrm{bo}}=R_{\mathrm{csm}}-R_{\mathrm{bo}}$ is the depth of the breakout shell, and the similarity variable is
\begin{equation}
\Xi=\frac{v_{\mathrm{bo}}\hat t}{f_0\Delta R_{\mathrm{bo}}}\,
y^{-(1+\mu n)/(n+1)},
\end{equation}
with $f_0$ being the velocity normalization. In terms of $y$ and $\Xi$, the fluid velocity, density, and pressure along each shell trajectory are \citep{Faran2019}
\begin{subequations}
\begin{align}
 v(y,\hat t)
 &=
 v_{\rm bo}
 y^{
 -\mu n/(n+1)}
 \mathcal V(\Xi),
 \\[3pt]
 \rho(y,\hat t)
 &=
 \rho_{\rm bo}
 y^{
 n/(n+1)}
 \Omega(\Xi),
 \label{eq:app_sakurai_surface_density}
 \\[3pt]
 P(y,\hat t)
 &=
 P_{\rm bo}
 y^{
 (n-2\mu n)/(n+1)}
 \mathcal P(\Xi).
\end{align}
\end{subequations}
Here the reference quantities $v_{\rm bo}$, $\rho_{\rm bo}$,
and $P_{\rm bo}$ are the corresponding values in the breakout shell ($y=1$) at $\hat t=0$.
The optical depth measured inward from the CSM edge at $\hat t =0$ is
\begin{equation}
\begin{aligned}
\tau(y)
&=\int_{R(y,0)}^{R_{\mathrm{csm}}}
\kappa\,\rho(R',0)\,dR'\\
&=
\frac{c}{v_{\mathrm t}}h_0\Theta
\left[
\frac{(n+1)M_{\rm bo}y}
{4\pi R_{\mathrm{csm}}^2h_0\rho_{\mathrm t}\Delta R_{\mathrm t}}
\right]
=
\frac{\kappa M_{\rm bo}y}{4\pi R_{\mathrm{csm}}^2},
\end{aligned}
\end{equation}
where $h_0=\rho(y,0)/\rho_{\mathrm{csm}}(y)$ relates the postshock density at SBO to the preshock density at the same radius, and 
$\Theta=\allowbreak \kappa\rho_{\rm t}\Delta R_{\rm t}v_{\rm t}/[c(n+1)]=\allowbreak \zeta_\Theta(\kappa/c)\allowbreak R_{\rm csm}^{-2}\allowbreak E_{\rm SN}^{1/2}\allowbreak M_{\rm ej}^{-(m-5)/[2(m-3)]}\allowbreak M_{\rm csm}^{(m-4)/(m-3)}$ is the normalized optical depth of the unshocked CSM between $R_{\mathrm t}$ and $R_{\mathrm{csm}}$ relative to $c/v_{\mathrm t}$,
with $\zeta_\Theta=\allowbreak n(s+n)^{s-1}/[4\pi(n+1)\mathcal{I}s^s]\,\zeta_{\rm t}$.

Using $\tau(1)\sim c/v_{\mathrm{bo}}$ for the optical depth from the breakout shell to the CSM edge gives
\begin{subequations}
\begin{flalign}
v_{\rm bo}
 &=f_0v_{\rm t}
 (f_0h_0\Theta)^{\beta_v}
\notag&&\\*[-2pt]
&=f_0\zeta_{\rm t}
 (f_0h_0\zeta_\Theta)^{\beta_v}
 \left(\frac{\kappa}{c}\right)^{\beta_v}
 E_{\rm SN}^{(1+\beta_v)/2}
\notag&&\\*[-2pt]
&\times
 M_{\rm ej}^{-\epsilon_m(1+\beta_v)}
 M_{\rm csm}^{-\beta_m+(1-\beta_m)\beta_v}
 R_{\rm csm}^{-2\beta_v},&&
\\[5pt]
\rho_{\rm bo}
 &=h_0\rho_{\rm t}
 (f_0h_0\Theta)^{-\beta_\rho}
\notag&&\\[-2pt]
&=\frac{h_0}{4\pi\mathcal{I}}
 \left(\frac{s+n}{s}\right)^s
 (f_0h_0\zeta_\Theta)^{-\beta_\rho}
 \left(\frac{\kappa}{c}\right)^{-\beta_\rho}
\notag&&\\[-2pt]
&\times
 E_{\rm SN}^{-\beta_\rho/2}
 M_{\rm ej}^{\epsilon_m\beta_\rho}
 M_{\rm csm}^{1-(1-\beta_m)\beta_\rho}
 R_{\rm csm}^{-3+2\beta_\rho},&&
\\[5pt]
t_{\rm bo}
 &\simeq
\frac{3\kappa}{c\rho_{\mathrm{bo}}}
\left(
\frac{M_{\mathrm{bo}}}
{4\pi R_{\mathrm{csm}}^2}
\right)^2
\notag&&\\[-2pt]
&\simeq
 \frac{3\kappa M_{\mathrm{bo}}\Delta R_{\mathrm{bo}}}
{4\pi R_{\mathrm{csm}}^2c(n+1)}
\notag&&\\[-2pt]
&=
\frac{3n}
{(n+1)(s+n)f_0\zeta_{\rm t}}
(f_0h_0\zeta_\Theta)^{-\beta_t}
\left(\frac{\kappa}{c}\right)^{-\beta_t}
\notag&&\\[-2pt]
&\times
E_{\rm SN}^{-(1+\beta_t)/2}
M_{\rm ej}^{\epsilon_m(1+\beta_t)}
M_{\rm csm}^{\beta_m-(1-\beta_m)\beta_t}
R_{\rm csm}^{1+2\beta_t},
 &&
\end{flalign}
\end{subequations}
where $\epsilon_m= (m-5)/[2(m-3)]$, $\beta_m= 1/(m-3)$, $\beta_v= \mu n/(1+n-\mu n)$, $\beta_\rho= n/(1+n-\mu n)$, and $\beta_t= (1+\mu n)/(1+n-\mu n)$. The pressure in the breakout shell is $P_{\mathrm{bo}}=[g_0/(h_0f_0^2)]\rho_{\mathrm{bo}}v_{\mathrm{bo}}^2$, where $g_0$ is the pressure normalization.
For given $n$ and $\gamma$, smooth passage through the sonic point selects a unique eigenvalue $\mu$ of the \citetalias{Sakurai1960} similarity equations.
Integrating these equations with this eigenvalue and the boundary values set by the shock jump conditions gives $f_0$, $h_0$, and $g_0$ at SBO. The breakout luminosity and the corresponding blackbody temperature at $\hat t=0$ are then given by
\begin{subequations}
\begin{flalign}
L_{\rm bo}
&\sim
4\pi R_{\rm csm}^{2}\times3P_{\rm bo}v_{\rm bo}
\notag&&\\[-2pt]
&\simeq
\frac{3g_0f_0}
{\mathcal{I}}
\left(\frac{s+n}{s}\right)^s
\zeta_{\rm t}^{3}
(f_0h_0\zeta_\Theta)^{\beta_L}
\left(\frac{\kappa}{c}\right)^{\beta_L}
\notag&&\\[-2pt]
&\times
E_{\rm SN}^{(3+\beta_L)/2}
M_{\rm ej}^{-\epsilon_m(3+\beta_L)}
\notag&&\\[-2pt]
&\times
M_{\rm csm}^{1-3\beta_m+(1-\beta_m)\beta_L}
R_{\rm csm}^{-1-2\beta_L},
&&
\\[5pt]
T_{\rm BB,bo}
&\sim \left[\frac{3P_{\rm bo}}{a}\right]^{1/4}
\notag&&\\[-2pt]
&=
\left[
\frac{3g_0}{4\pi a\mathcal{I}}
\left(\frac{s+n}{s}\right)^s
\zeta_{\rm t}^{2}
(f_0h_0\zeta_\Theta)^{-\beta_P}
\right]^{1/4}
\notag&&\\[-2pt]
&\times
\left(\frac{\kappa}{c}\right)^{-\beta_P/4}
E_{\rm SN}^{(2-\beta_P)/8}
M_{\rm ej}^{-\epsilon_m(2-\beta_P)/4}
\notag&&\\[-2pt]
&\times
M_{\rm csm}^{[1-2\beta_m-(1-\beta_m)\beta_P]/4}
R_{\rm csm}^{-3/4+\beta_P/2},&&
\end{flalign}
\end{subequations}
where $\beta_P=\beta_\rho-2\beta_v$, 
$\beta_L=3\beta_v-\beta_\rho$, and the radiation constant is $a=4\sigma_{\rm SB}/c$.

After SBO, the radiation energy density $e_{\mathrm{rad}}$ in each shell evolves through adiabatic cooling and diffusion. Here, we adopt a treatment similar to that of \citet{Nakar2010} and \citet{Faran2019}, and then extend those analyses to the reverse shock and the subsequent cooling tail.
Specifically, with radiation pressure $e_{\mathrm{rad}}/3$ and radial diffusive flux $F=-[c/(3\kappa\rho)]\,\partial_R e_{\mathrm{rad}}$, energy conservation for a mass shell gives
\begin{equation}
\frac{D e_{\mathrm{rad}}}{D\hat t}
-\frac{4e_{\mathrm{rad}}}{3\rho}\frac{D\rho}{D\hat t}
=-\frac{1}{R^2}\frac{\partial}{\partial R}\!\left(R^2F\right),
\end{equation}
where $D/D\hat t=(\partial_{\hat t})_R+v\,(\partial_R)_{\hat t}$ is the time derivative at fixed mass coordinate $y$. Using $(\partial_R y)_{\hat t}=-4\pi R^2\rho/M_{\mathrm{bo}}$ and $\mathcal E=e_{\mathrm{rad}}/(3P_{\mathrm{bo}})$, we obtain
\begin{equation}
\frac{\partial\mathcal E}{\partial\hat t}
-\frac{4}{3}\mathcal E\frac{\partial\ln\rho}{\partial\hat t}
=
\frac{\rho}{\rho_{\mathrm{bo}}t_{\mathrm{bo}}}
\frac{\partial}{\partial y}
\left[
\left(\frac{R}{R_{\mathrm{csm}}}\right)^4
\frac{\partial\mathcal E}{\partial y}
\right],
\label{eq:energy_diff_y}
\end{equation}
where the dynamical response to radiative losses is neglected for simplicity.\footnote{This approximation is most reliable before substantial radiative leakage and during the later homologous expansion, when radiative losses have little effect on the velocity and density profiles \citep{Sapir2011,Faran2019}. A more accurate description near breakout requires coupled hydrodynamics and radiation transport calculations \citep{Sapir2014}.}
During planar expansion, we take $R\simeq R_{\mathrm{csm}}$ and use the density profile $\rho/\rho_{\mathrm{bo}}=y^{n/(n+1)}\Omega(\Xi)$ from Equation~(\ref{eq:app_sakurai_surface_density}).
The planar solution satisfies the photon escape condition $\mathcal E(0,\hat t)=0$ and the deep adiabatic condition
$\mathcal E/[y^{n(1-2\mu)/(n+1)}\mathcal P(\Xi)]\to1$ in the region unaffected by diffusion. The adiabatic \citetalias{Sakurai1960} profile gives $\partial_y\mathcal E\to\infty$ as $y\to0$. To initialize the planar solution, the radiation energy density is evolved by diffusion for a time $t_{\mathrm{bo}}$ using the initial adiabatic density profile. The resulting initial energy profile $\mathcal E(y,0)=\mathcal E_i(y)$ then satisfies
\begin{equation}
 (n+2)y^{n/(n+1)}\mathcal E_i'' +(n+1)y\mathcal E_i' -n(1-2\mu)\mathcal E_i=0.
\end{equation}

The dimensionless outward luminosity at the surface is defined as
\begin{equation}
\mathcal L\left(\frac{\hat t}{t_{\mathrm{bo}}}\right)
=\left[\left(\frac{R}{R_{\rm csm}}\right)^4\frac{\partial\mathcal E}{\partial y}\right]_{y=0}.
\end{equation}
We calculate the planar luminosity from the surface gradient of the solution to Equation~(\ref{eq:energy_diff_y}) with the initial profile $\mathcal E_i(y)$. In the later planar phase satisfying $\Xi\gg1$, the \citetalias{Sakurai1960} solution scales asymptotically as $\mathcal V(\Xi)\simeq\alpha_{\mathcal V}(n)$, $ \Omega(\Xi)\propto\Xi^{-1}$, and $\mathcal P(\Xi)\propto\Xi^{-4/3}$, where $\alpha_{\mathcal V}(n)=\lim_{\Xi\to\infty}\mathcal V(\Xi)$. The terminal velocity profile is then
$ v(y)
 =
 v_{\mathrm{max}}
 y^{-\lambda_n}$, where $\lambda_n=\mu n/(n+1)$ and
$v_{\mathrm{max}}=\alpha_{\mathcal V}(n)v_{\mathrm{bo}}$.
Neighboring shells coast at different terminal velocities, so their separation increases linearly with $\hat t$. The optical depth above each shell, $\tau(y,\hat t)\simeq\kappa M_{\mathrm{bo}}y/(4\pi R_{\mathrm{csm}}^2)$, remains nearly constant throughout the planar phase. The diffusion shell therefore approaches a fixed mass coordinate of
$y_{\mathrm{diff}}\simeq[3\lambda_n\alpha_{\mathcal V}(n)]^{-1/(1-\lambda_n)}$. Nevertheless, deeper shells at $y>y_{\rm diff}$ leak a small fraction of their energy through diffusion as they expand. 
The accumulated leakage moves the luminosity shell $y_{\rm lum}=\ell(\hat t)^{1/(1-\lambda_n)}>y_{\rm diff}$ slowly inward, where $\ell(\hat t)=1+\ln(1+\hat t/t_{\rm bo})$ \citep{Faran2019}. 
The planar solution of Equation~(\ref{eq:energy_diff_y}) with $\Xi \gg1$ asymptotically gives the dimensionless factor $\mathcal L \propto\left(\hat t/t_{\mathrm{bo}}\right)^{-4/3}\ell(\hat t)^{p_{\mathrm{pl}}}
 $, where $p_{\mathrm{pl}}=(1-2\mu n)/[3(n+1-\mu n)]$.
The planar phase ends when the breakout shell has traveled a distance comparable to $R_{\mathrm{csm}}$, at $t_{\mathrm{sph}}\sim R_{\mathrm{csm}}/v_{\mathrm{max}}$.
By this time, the volume of a coasting shell grows as $ \hat t^3$. The optical depth above the shell therefore falls as $\hat t^{-2}$, and the luminosity shell has reached
$y_{\rm lum,sph}=\ell_{\rm sph}^{1/(1-\lambda_n)}$, where
$\ell_{\rm sph}=\ell(t_{\rm sph})=1+\ln\left(1+t_{\rm sph}/t_{\rm bo}\right)$. 

During the transition after $t_{\mathrm{sph}}$, the diffusion shell moves inward toward the luminosity shell at $y_{\mathrm{lum,sph}}$ through the radiation profile established during planar expansion.\footnote{
The duration of this stage is too short for the deeper shells 
($y>y_{\rm lum,sph}$) to radiate a significant fraction of
their internal energy and form a new, deeper luminosity shell \citep{Faran2019}. The escaping radiation therefore continues to come from the diffusive energy profile established during planar expansion, which is dominated by the shell at $y_{\rm lum,sph}$. 
} 
Within the shocked CSM, the diffusion shell follows $y_{\mathrm{diff}}\simeq\left[(\hat t/t_{\mathrm{sph}})^2/(3\lambda_n\alpha_{\mathcal V}(n))\right]^{1/(1+\lambda_n)}$ until it reaches the contact discontinuity ($y_{\mathrm{diff}}=y_{\mathrm{csm}}= M_{\mathrm{csm}}/M_{\mathrm{bo}}$) at $t_{\mathrm{cd}}\simeq t_{\mathrm{sph}}\sqrt{3\lambda_n\alpha_{\mathcal V}(n)}\,y_{\mathrm{csm}}^{(1+\lambda_n)/2}$. Farther in, the shocked ejecta expand as $R\propto\hat t^\alpha$, and the diffusion depth follows $y_{\mathrm{diff}}\simeq y_{\mathrm{csm}}(\hat t/t_{\mathrm{cd}})^{\alpha+1}$. Depending on whether $y_{\mathrm{lum,sph}}$ lies in the shocked CSM or the shocked ejecta, solving $y_{\mathrm{diff}}(t_{\mathrm{tr}})=y_{\mathrm{lum,sph}}$ gives
\begin{equation}
 t_{\rm tr}\simeq
 \begin{cases}
 \displaystyle
 t_{\rm sph}\sqrt{3\lambda_n\alpha_{\mathcal V}(n)}
 \,y_{\rm lum,sph}^{(1+\lambda_n)/2},
 &y_{\rm lum,sph}\leq y_{\rm csm},\\[10pt]
 \displaystyle
 t_{\rm cd}
 \left(
 \frac{y_{\rm lum,sph}}{y_{\rm csm}}
 \right)^{1/(\alpha+1)},
 &y_{\rm csm}<y_{\rm lum,sph}\leq y_{\rm rs}.
 \end{cases}
\end{equation}
Here  $y_{\mathrm{rs}}=M_{\mathrm{sh}}/M_{\mathrm{bo}}$ denotes the mass coordinate of the reverse shock.

This transition phase ends at $\min[t_{\rm tr},t_{\rm cd}]$.
If $t_{\rm tr}<t_{\rm cd}$, the diffusion front reaches deeper shells of the shocked CSM that remained approximately adiabatic during the planar phase. In either case, it then enters the shocked ejecta at $t_{\mathrm{cd}}$ and recedes through this region to the reverse shock at  $t_{\rm rs}\simeq t_{\rm cd}(y_{\rm rs}/y_{\rm csm})^{1/(\alpha+1)}$, beyond which the remaining radiation powers the cooling tail. 
The source bolometric luminosity is then
\begin{equation}
L_{\rm src}(\hat t)=
\begin{cases}
L_{\rm bo}
\exp\!\left[
1-\dfrac{t_{\rm bo}}{\hat t+t_{\rm bo}}
\right],
&-t_{\rm bo}<\hat t<0,\\[10pt]
L_{\rm bo}
\dfrac{\mathcal L(\hat t/t_{\rm bo})}{\mathcal L(0)},
&0\leq\hat t<t_{\rm sph},\\[10pt]
L_{\rm sph}
\left(\dfrac{\hat t}{t_{\rm sph}}\right)^{-p_{\rm tr}},
&\begin{aligned}
&t_{\rm sph}\leq\hat t\\[-2pt]
&\quad<\min(t_{\rm tr},t_{\rm cd}),
\end{aligned}\\[10pt]
L_{\rm tr}
\left(\dfrac{\hat t}{t_{\rm tr}}\right)^{-p_{\rm sph}},
&t_{\rm tr}\leq\hat t<t_{\rm cd},\\[10pt]
L_{\rm cd}
\left(\dfrac{\hat t}{t_{\rm cd}}\right)^{-p_{\rm cd}},
&t_{\rm cd}\leq\hat t\leq t_{\rm rs},\\[10pt]
L_{\rm rs}K(\hat t),
&\hat t>t_{\rm rs}.
\end{cases}
\end{equation}
Here $L_{\rm sph}=L_{\rm bo}
\mathcal L(t_{\rm sph}/t_{\rm bo})/\mathcal L(0)$
is the planar luminosity evaluated at $t_{\rm sph}$.
For $t_{\mathrm{sph}}\leq\hat t<\min(t_{\mathrm{tr}},t_{\mathrm{cd}})$, the specific radiation energy profile evolves as $e_{\rm rad}/\rho\propto
\hat t^{-1}y^{-\lambda_n/3}$.
Since $y_{\rm diff}\propto\hat t^{2/(1+\lambda_n)}$,
the luminosity estimate
$L\sim M_{\rm bo}y_{\rm diff}
(e_{\rm rad}/\rho)_{y_{\rm diff}}/\hat t$
gives $L\propto\hat t^{-p_{\rm tr}}$, with
$p_{\rm tr}=8\lambda_n/[3(1+\lambda_n)]
=8\mu n/[3(n+1+\mu n)]$.
The luminosity at $t_{\rm tr}$ is therefore
$L_{\rm tr}=L_{\rm sph}
(t_{\rm tr}/t_{\rm sph})^{-p_{\rm tr}}$
when $t_{\rm tr}<t_{\rm cd}$.
After the diffusion shell reaches $y_{\rm lum,sph}$
within the CSM, the specific radiation energy follows the adiabatic profile
$e_{\rm rad}/\rho\propto
\hat t^{-1}y^{-\lambda_n+1/[3(n+1)]}$.
The same luminosity estimate then gives $L\propto\hat t^{-p_{\mathrm{sph}}}$, with $p_{\mathrm{sph}}=(12\mu n-2)/[3(n+1+\mu n)]$. If $t_{\rm tr}<t_{\rm cd}$, this decline continues until the diffusion front
reaches the contact discontinuity, giving
$L_{\rm cd}=L_{\rm tr}
(t_{\rm cd}/t_{\rm tr})^{-p_{\rm sph}}$.
For $t_{\rm cd}\leq t_{\rm tr}$, the luminosity at the end of the transition is
$L_{\rm cd}=L_{\rm sph}
(t_{\rm cd}/t_{\rm sph})^{-p_{\rm tr}}$. Between $t_{\mathrm{cd}}$ and $t_{\mathrm{rs}}$, the diffusion front recedes through the shocked ejecta and adiabatic expansion gives $e_{\mathrm{rad}}/\rho\propto R^{-1}\propto\hat t^{-\alpha}$. During interaction with the inner $r^{-s}$ CSM, the energy per unit mass deposited by the reverse shock follows $\propto v^2\propto[M_{\rm ej}(>v)]^{-2\beta_m}$ and the adopted mass dependence for the shocked ejecta gives $e_{\rm rad}/\rho\propto
\hat t^{-\alpha}y^{-2\beta_m}$.
Since $y_{\mathrm{diff}}\propto\hat t^{\alpha+1}$, the luminosity declines as $L\propto\hat t^{-p_{\mathrm{cd}}}$ and reaches $L_{\mathrm{rs}}=L_{\mathrm{cd}}(t_{\mathrm{rs}}/t_{\mathrm{cd}})^{-p_{\mathrm{cd}}}$ at $t_{\mathrm{rs}}$, with $p_{\mathrm{cd}}=2(\alpha+1)\beta_m=2(\alpha+1)/(m-3)$.

After $t_{\mathrm{rs}}$, radiation can escape from the entire shocked reservoir. Its subsequent emission is approximated
by cooling of the remaining radiation without further
heating \citep{Arnett1980,Margalit2022}. In this phase, the rarefaction front has
crossed the reverse shock, and the shocked material is approximated as a uniform shell expanding homologously with outer and inner velocities
$v_{\rm out}=v_{\mathrm{max}}$ and
$v_{\rm in}=v_{\mathrm{max}}y_{\rm csm}^{-\lambda_n}
(y_{\rm rs}/y_{\rm csm})^{-\beta_m}$.
Its mean density is
$\bar\rho(\hat t)=
3M_{\rm sh}/[4\pi(v_{\rm out}^3-v_{\rm in}^3)\hat t^3]$,
and the radiation diffuses across the shell on a timescale of
$\sim3\kappa\bar\rho\,[(v_{\rm out}-v_{\rm in})\hat t]^2/c
= t_{\rm d}^2/\hat t$, where $t_{\rm d}^2=
9\kappa M_{\rm sh}(v_{\rm out}-v_{\rm in})^2/
[4\pi c(v_{\rm out}^3-v_{\rm in}^3)]$. The radiation energy equation is then approximated by $\partial_{\hat t}\mathcal E+4\mathcal E/\hat t\simeq(\hat t\,y_{\mathrm{rs}}^2/t_{\mathrm d}^2)(\partial_y^2\mathcal E)$ and the reflecting inner boundary imposes $\partial_y\mathcal E(y_{\rm rs},\hat t)=0$. At $\hat t=t_{\rm rs}$, a quadratic profile satisfying both conditions is adopted as
$\mathcal E(y,t_{\rm rs})=
\mathcal E_0[2y/y_{\rm rs}-(y/y_{\rm rs})^2]
=\sum_{k=1}^{\infty}C_k\sin(q_k y/y_{\rm rs})$,
where $\mathcal E_0$ is a normalization constant. The subsequent solution is described by the decay of the eigenmodes, giving 
\begin{equation}
\begin{aligned}
\mathcal E(y,\hat t)
={}&
\left(\frac{t_{\rm rs}}{\hat t}\right)^4
\sum_{k=1}^{\infty}
C_k\sin\!\left(\frac{q_k y}{y_{\rm rs}}\right)
\\
&\times
\exp\!\left[
-\frac{q_k^2(\hat t^2-t_{\rm rs}^2)}
{2t_{\rm d}^2}
\right],
\end{aligned}
\end{equation}
where $q_k=(k-1/2)\pi$ and
$C_k=(2\mathcal E_0/y_{\rm rs})
\int_0^{y_{\rm rs}}
[2y/y_{\rm rs}-(y/y_{\rm rs})^2]
\sin(q_k y/y_{\rm rs})\,dy
=4\mathcal E_0/q_k^3$.
Since the luminosity satisfies
$L\propto\hat t^4
\left.\partial_y\mathcal E\right|_{y=0}$,
the normalized cooling kernel is
\begin{equation}
K(\hat t)=
\frac{
\displaystyle\sum_{k=1}^{\infty}q_k^{-2}
\exp\!\left[
-\frac{q_k^2(\hat t^2-t_{\rm rs}^2)}
{2t_{\rm d}^2}
\right]
}{
\displaystyle\sum_{k=1}^{\infty}q_k^{-2}
}.
\end{equation}

\section{Thermalization and Temperature}
\label{app:temperature_evolution}
The breakout color temperature is estimated from the ratio of the emergent energy flux to the photon number flux. At a given radiation energy density, a photon deficit in the shocked gas raises the mean photon energy above the blackbody value. This deficit depends on the cumulative number of photons produced by free--free emission along each adiabatic trajectory. Their production rate per unit volume is $\dot n_{\mathrm{ff}}(\rho,T_{\mathrm{BB}})
=a_{\mathrm{ff}}g_{\mathrm{ff}}\rho^2T_{\mathrm{BB}}^{-1/2}$, where $T_{\mathrm{BB}}(y,\hat t)= T_{\rm BB,bo}
\mathcal{E}(y,\hat t)^{1/4}$ is the blackbody temperature corresponding to the local radiation energy density. Here, $a_{\mathrm{ff}}=3.5\times10^{36}\,\mathrm{cm^3\,g^{-2}\,s^{-1}\,K^{1/2}}$ is the free--free photon production coefficient and $g_{\mathrm{ff}}$ is the Gaunt factor.
The forward shock reaches shell $y$ at $\hat t=-\Delta t_{\mathrm{sh}}(y)$. At SBO ($\hat t=0$), the thermal coupling parameter of this shell is estimated from the free--free photon production along its adiabatic trajectory as
\begin{equation}
\eta_i(y)\simeq
\left[
\int_{-\Delta t_{\mathrm{sh}}(y)}^{0}
\left.
\frac{\dot n_{\mathrm{ff}}(\rho,T_{\mathrm{BB}})}
{n_{\mathrm{BB}}(T_{\mathrm{BB}})}
\right|_y
\,d\hat t
\right]^{-1},
\end{equation}
where $n_{\mathrm{BB}}(T_{\mathrm{BB}})\simeq aT_{\mathrm{BB}}^3/(3k_{\mathrm B})$ and
$\Delta t_{\mathrm{sh}}(y)\simeq
\{(n+1)f_0/[3(1+\mu n)]\}\allowbreak
h_0^{(1+\mu n)/(n+1)}t_{\mathrm{bo}}\,
y^{(1+\mu n)/(n+1)}$.
Within the self-similar solution of \citetalias{Sakurai1960}, the mass elements share the same dimensionless expansion history, and the spatial dependence therefore reduces to
$\eta_i(y)\propto
y^{-(8+9n+22\mu n)/[8(n+1)]}$. 
The Comptonization correction factor $\xi(T_{\mathrm e},\rho)$ quantifies the contribution of low-energy free--free photons that are upscattered before reabsorption, where $T_{\mathrm e}$ denotes the temperature of electrons in Compton equilibrium with the local radiation field.
With $Y(T_{\mathrm e},\rho)=3[\rho/(10^{-9}\,\mathrm{g\,cm^{-3}})]^{-1/2}\allowbreak
[k_{\mathrm B}T_{\mathrm e}/(100\,\mathrm{eV})]^{9/4}$
characterizing the photon energy range available for Compton upscattering, the correction is 
\begin{equation}
\xi(T_{\mathrm e},\rho)=
\begin{cases}
1, & Y\leq1,\\[2pt]
\max\!\left[1,\frac12\ln Y(1.6+\ln Y)\right],
&Y>1 .
\end{cases}
\end{equation}

The emergent photon number flux depends on the local free--free photon production rate, corrected by $\xi$, and on diffusion through the shocked gas. With the number density of these photons $n_{\mathrm{ff}}$ normalized as $\mathcal N(y,\hat t)=n_{\mathrm{ff}}(y,\hat t)/n_{\mathrm{BB}}(T_{\mathrm{BB,bo}})$, photon number conservation on the hydrodynamic background adopted in
Appendix~\ref{app:luminosity} gives
\begin{equation}
\begin{aligned}
\frac{\partial\mathcal N}{\partial\hat t}
-\mathcal N
\frac{\partial\ln\rho}{\partial\hat t}
=
\frac{\rho}{\rho_{\mathrm{bo}}t_{\mathrm{bo}}}
\frac{\partial}{\partial y}
\left[
\left(\frac{R}{R_{\mathrm{csm}}}\right)^4
\frac{\partial\mathcal N}{\partial y}
\right]
+\mathcal S,
\end{aligned}
\label{eq:app_photon_number_diffusion}
\end{equation}
where 
\begin{equation}
\mathcal S\simeq
\frac{\xi(T_{\mathrm e},\rho)a_{\mathrm{ff}}g_{\mathrm{ff}}
\rho^2T_{\mathrm e}^{-1/2}}
{n_{\mathrm{BB}}(T_{\mathrm{BB,bo}})}
\left[1-\left(\frac{T_{\mathrm{BB}}}{T_{\mathrm e}}\right)^4\right]
\end{equation}
is the normalized net photon production rate with the temperatures given by $
T_{\mathrm{BB}}
=T_{\mathrm{BB,bo}}\mathcal E^{1/4}$ and
$ T_{\mathrm e}\simeq
T_{\mathrm{BB,bo}}\mathcal E/\mathcal N $. The photon number density satisfies the surface escape condition $\mathcal N(0,\hat t)=0$ and approaches its deep adiabatic limit $\mathcal N/\mathcal{E}^{3/4}\rightarrow 1$. Integrating Equation~(\ref{eq:app_photon_number_diffusion}) over a diffusion interval
$t_{\mathrm{bo}}$ gives the initial photon profile at $\hat t=0$ as
\begin{equation}
\begin{aligned}
\mathcal N_i(y)\simeq{}&
\int_0^\infty
\mathcal G(y,y',t_{\mathrm{bo}})\,
y'^{3n(1-2\mu)/[4(n+1)]}
\\
&\times
\min\!\left[
1,\,
\left(\frac{\xi[T_{\mathrm{e,fs}}(y'),\rho_{\mathrm{fs}}(y')]}{\eta_i(y')}\right)^2
\right]\,dy'
\\
&+\int_0^{t_{\mathrm{bo}}}dt'\int_0^\infty dy'\,
\\
&\quad\times\mathcal G(y,y',t_{\mathrm{bo}}-t')\,
\mathcal S(y',t'-t_{\mathrm{bo}}), 
\end{aligned}
\label{eq:app_initial_photon_profile}
\end{equation}
where $\mathcal G$ is the corresponding Green function. Here $T_{\mathrm{e,fs}}(y')$ and $\rho_{\mathrm{fs}}(y')$
are evaluated immediately after the forward shock reaches shell $y'$. Comparing the photon number density from Equation~(\ref{eq:app_initial_photon_profile}) with the blackbody value at $T_{\mathrm{BB}}$ gives the thermal coupling parameter of the breakout shell,
\begin{equation}
\begin{aligned}
\eta_{\mathrm{bo}}
&= \xi_{\mathrm{bo}}
\left[\frac{\mathcal E_i(1)^{3/4}}{\mathcal N_i(1)}\right]^{1/2}
\\
&\simeq \zeta_\eta\,
E_{\mathrm{SN}}^{(\epsilon_v+\beta_\eta)/2}
M_{\mathrm{ej}}^{-\epsilon_m(\epsilon_v+\beta_\eta)}
\\
&\times
M_{\mathrm{csm}}^{\,\epsilon_\rho-\beta_m\epsilon_v+(1-\beta_m)\beta_\eta}
R_{\mathrm{csm}}^{-3\epsilon_\rho-2\beta_\eta},
\end{aligned}
\end{equation}
where $\xi_{\mathrm{bo}}=\xi[T_{\mathrm e}(1,0),\rho_{\mathrm{bo}}]$,
$\beta_\eta=\beta_v\epsilon_v-\beta_\rho\epsilon_\rho$, and
$\zeta_\eta=\allowbreak
\xi_{\mathrm{bo}}\mathcal E_i(1)^{3/8}\mathcal N_i(1)^{-1/2}\allowbreak
(f_0\zeta_{\mathrm t}/v_{\mathrm{bo}})^{\epsilon_v}\allowbreak
{\bigl\{h_0[(s+n)/s]^s/(4\pi\mathcal I\rho_{\mathrm{bo}})\bigr\}^{\epsilon_\rho}}\allowbreak
(f_0h_0\zeta_\Theta\kappa/c)^{\beta_\eta}$.
Photon profiles computed for separate variations in breakout velocity and density give the indices
$\epsilon_v=\allowbreak\partial\ln[\xi_{\mathrm{bo}}/\sqrt{\mathcal N_i(1)}]\allowbreak/\partial\ln v_{\mathrm{bo}}$
and $\epsilon_\rho=\allowbreak\partial\ln[\xi_{\mathrm{bo}}/\sqrt{\mathcal N_i(1)}]\allowbreak/\partial\ln\rho_{\mathrm{bo}}$.

As the photon number density evolves from its breakout profile $\mathcal N_i(y)$, its surface gradient determines the escaping photon number flux.
The corresponding dimensionless photon number flux is
\begin{equation}
\begin{aligned}
\mathcal Q\!\left(\frac{\hat t}{t_{\mathrm{bo}}}\right)
&=\left[\left(\frac{R}{R_{\rm csm}}\right)^4\frac{\partial\mathcal N}{\partial y}\right]_{y=0},
\end{aligned}
\end{equation}
which, together with the dimensionless luminosity $\mathcal L$, gives an estimate of the color temperature as
\begin{equation}
T_{\mathrm{col}}(\hat t)
\simeq T_{\mathrm{BB,bo}}
\frac{\mathcal L(\hat t/t_{\mathrm{bo}})}
{\mathcal Q(\hat t/t_{\mathrm{bo}})}.
\end{equation}
Before SBO, the bolometric luminosity rises rapidly as radiation diffuses ahead of the forward shock, while breakout calculations show little variation in color temperature near the luminosity peak \citep{Sapir2013,Shussman2016}.  We therefore adopt a constant color temperature $T_{\mathrm{col}}\simeq T_{\mathrm{col,bo}}$ for $-t_{\mathrm{bo}}<\hat t<0$ following \citet{Irwin2025}. 

For a given bolometric luminosity, the effective temperature depends on the photospheric radius $R_{\mathrm{ph}}=R(y_{\mathrm{ph}},\hat t)$, where $y_{\mathrm{ph}}$ satisfies
$
\tau(y_{\rm ph},\hat t)=\kappa M_{\mathrm{bo}}\int_0^{y_{\rm ph}}R(y',\hat t)^{-2}\,dy'/(4\pi)
=2/3
$. 
If the energy and photon number fluxes are approximately conserved through the overlying atmosphere, the Eddington approximation gives 
\begin{equation}
\left.\frac{\partial\mathcal E}{\partial\tau}\right|_{\mathrm{ph}}
\simeq\frac34\mathcal E_{\mathrm{ph}},
\qquad
\left.\frac{\partial\mathcal N}{\partial\tau}\right|_{\mathrm{ph}}
\simeq\frac34\mathcal N_{\mathrm{ph}}.
\end{equation}
Here $\mathcal E_{\mathrm{ph}}=\mathcal E(y_{\mathrm{ph}},\hat t)$, $\mathcal N_{\mathrm{ph}}=\mathcal N(y_{\mathrm{ph}},\hat t)$, and $
\partial_y\tau
=\kappa M_{\mathrm{bo}}/(4\pi R^2)
$. Since $T_{\mathrm{eff}}\simeq T_{\mathrm{BB,bo}}\,\mathcal E_{\mathrm{ph}}^{1/4}$ at $\tau=2/3$, the color correction factor is 
\begin{equation}
f_{\mathrm{col}}=
\frac{T_{\mathrm{col}}}{T_{\mathrm{eff}}}
\simeq
\frac{\mathcal E_{\mathrm{ph}}^{3/4}}
{\mathcal N_{\mathrm{ph}}}.
\label{eq:f_col_ph}
\end{equation}

To clarify the underlying physics of
Equation~(\ref{eq:f_col_ph}), 
we relate the radiation energy density and photon number density at the photosphere to their values at a deeper reference depth $y_*>y_{\mathrm{ph}}$.  Integrating the diffusion relations between $y_{\mathrm{ph}}$ and $y_*$ gives
$\mathcal E_*/\mathcal E_{\mathrm{ph}}\simeq1+\mathcal J_{\mathcal E}$ and
$\mathcal N_*/\mathcal N_{\mathrm{ph}}\simeq1+\mathcal J_{\mathcal N}$, where
\begin{subequations}
\begin{align}
\mathcal J_{\mathcal E}&\simeq
\frac{3\kappa M_{\mathrm{bo}}R_{\mathrm{ph}}^2}
{16\pi R_{\mathrm{csm}}^4\mathcal L}
\int_{y_{\mathrm{ph}}}^{y_*}
\frac{\partial\mathcal E}{\partial y}\,dy,\\*[3pt]
\mathcal J_{\mathcal N}&\simeq
\frac{3\kappa M_{\mathrm{bo}}R_{\mathrm{ph}}^2}
{16\pi R_{\mathrm{csm}}^4\mathcal Q}
\int_{y_{\mathrm{ph}}}^{y_*}
\frac{\partial\mathcal N}{\partial y}\,dy.
\end{align}
\end{subequations}
The color correction is then
\begin{equation}
f_{\mathrm{col}}\simeq
\frac{\mathcal E_*^{3/4}}{\mathcal N_*}
\frac{1+\mathcal J_{\mathcal N}}{(1+\mathcal J_{\mathcal E})^{3/4}}.
\end{equation}
The ratio $\mathcal E_*^{3/4}/\mathcal N_*$ exceeds unity when the shell at $y_*$ contains fewer photons than a blackbody of the same energy density. The two diffusion integrals describe how the energy and photon number densities change between this shell and the photosphere. Equivalently, $T_{\mathrm{col}}\simeq T_{\mathrm e}(y_*,\hat t)\allowbreak
(1+\mathcal J_{\mathcal N})/(1+\mathcal J_{\mathcal E})$. 
When the shocked gas is out of thermal equilibrium,  $y_*$ is given by the luminosity shell ($y_*=y_{\mathrm{lum}}$) during planar expansion and by the diffusion shell ($y_*=y_{\mathrm{diff}}$) in spherical expansion once the newly exposed shell dominates the emission.
\begin{figure}[tbp]
\centering
\includegraphics[width=1\columnwidth]{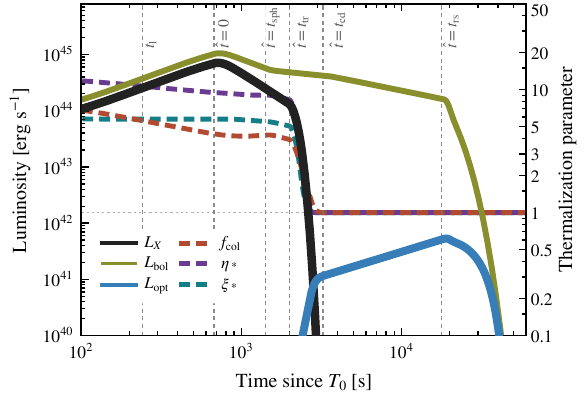}
\caption{Bolometric, X-ray, and optical luminosities from SBO and shock cooling for the model shown in Figure~\ref{fig:model_fit}.
The dashed curves on the right axis show the color correction $f_{\mathrm{col}}$ and the thermal coupling and Comptonization factors $\eta_*$ and $\xi_*$ at $y_*$.}
\label{fig:luminosity_bands}
\end{figure}
If net photon production and energy exchange are negligible above $y_*$, the mean energy of escaping photons changes little between this shell and the photosphere.
In this limit, $\mathcal J_{\mathcal N}\sim\mathcal J_{\mathcal E}$ and the color temperature can be given by $T_{\mathrm{col}}\sim T_{\mathrm e}(y_*,\hat t)\sim T_{\mathrm {BB}}(y_*,\hat t)(\eta/\xi)^2$. 
When thermalization extends outside the luminosity or diffusion shell, the outermost shell that can maintain thermal equilibrium defines the color depth $y_{\mathrm{cl}}$, where $\eta(y_{\mathrm{cl}},\hat t)/\xi\simeq1$ \citep{Nakar2010,Faran2019}. In this case, taking $y_*=y_{\mathrm{cl}}$ and approximating $\mathcal N_{*}\sim\mathcal E_{*}^{3/4}$ gives
$T_{\mathrm{col}}\simeq T_{\mathrm{BB}}(y_{\mathrm{cl}},\hat t)$.
If thermal equilibrium extends to the photosphere,
$\mathcal N_{\mathrm{ph}}\rightarrow\mathcal E_{\mathrm{ph}}^{3/4}$,
and Equation~(\ref{eq:f_col_ph}) gives
$f_{\mathrm{col}}\rightarrow1$ and
$T_{\mathrm{col}}\rightarrow T_{\mathrm{eff}}$.

Figure~\ref{fig:luminosity_bands} shows how the radiation approaches thermal equilibrium between the X-ray peak and the early optical rise.
Near the X-ray peak, the emitting shell remains photon deficient even with Compton upscattering ($\eta_*>\xi_*$).
The color temperature falls slowly during planar expansion and more rapidly toward $T_{\mathrm{eff}}$ after $t_{\mathrm{tr}}$.
As the diffusion front recedes into denser shells where photon production was more efficient, $\eta_*/\xi_*$ approaches unity.
By the time the diffusion front reaches the contact discontinuity, $f_{\mathrm{col}}\simeq1$ and the soft X-ray band lies on the Wien tail of the model spectrum.
As $T_{\mathrm{col}}$ falls, the X-rays fade rapidly even though the bolometric luminosity declines slowly ($p_{\mathrm{sph}}\simeq0.28$, Appendix~\ref{app:luminosity}).
Between $5000$ and $15{,}000\,\mathrm{s}$ after $T_0$, the diffusion front recedes through the shocked ejecta. Over this interval, the source luminosity declines as $L_{\mathrm{src}}\propto t^{-p_{\mathrm{cd}}}\propto t^{-0.59}$ and the photospheric radius grows as $R_{\mathrm{ph}}\propto t^{0.72}$, giving $T_{\mathrm{col}}\simeq T_{\mathrm{eff}}\propto t^{-0.50}$. In the Rayleigh--Jeans limit, Equation~(\ref{eq:optical_slope}) gives an optical rise with a slope of $3q-p\simeq0.94$.
Shortly after the diffusion front reaches the reverse shock, the optical light curve peaks about $1.9\times10^4\,\mathrm{s}$ after $T_0$ because the bolometric luminosity begins to fall too rapidly for the growing optical fraction to keep $L_{\mathrm{opt}}$ rising.

\clearpage
\onecolumngrid
\section{Posterior Distributions}
\label{app:posterior}

\begin{figure}[ht!]
\centering
\includegraphics[width=1\textwidth]{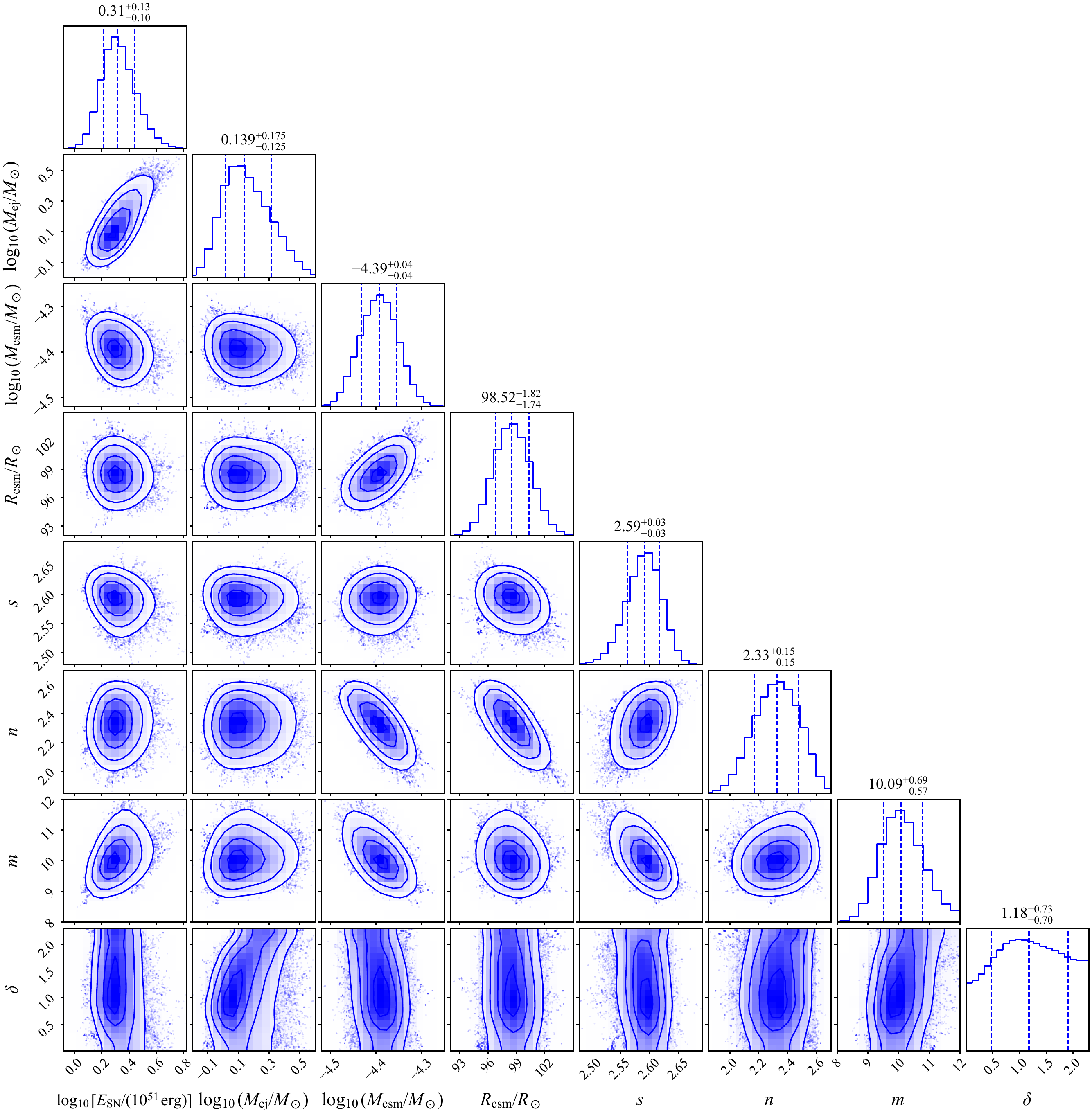}
\caption{Posterior distributions of the model parameters related to the early emission. The diagonal panels show the one-dimensional marginal distributions with dashed lines at the 16th, 50th, and 84th percentiles.}
\label{fig:posterior}
\end{figure}
\clearpage
\twocolumngrid

\end{document}